\documentclass[10pt,twocolumn,letterpaper]{article}

\usepackage[pagenumbers]{cvpr} % To force page numbers, e.g. for an arXiv version

\definecolor{cvprblue}{rgb}{0.21,0.49,0.74}
\usepackage[pagebackref,breaklinks,colorlinks,allcolors=cvprblue]{hyperref}

\def\confName{CVPR}
\def\confYear{2027}

\title{Complementary Internal Responses for Input-Level Backdoor Detection in Text-to-Image Diffusion Models}

\author{
Tianxin Chen$^{1}$ \quad
Wenbo Jiang$^{2}$ \quad
Junru Wu$^{1}$ \quad
Zhirun Zheng$^{3}$ \quad
Cheng Huang$^{1,*}$ \\[0.5em]
{\normalsize $^{1}$Fudan University, Shanghai, China} \\
{\normalsize $^{2}$University of Electronic Science and Technology
of China, Chengdu, China} \\
{\normalsize $^{3}$Department of Computer Science,
City University of Hong Kong, Hong Kong, China} \\[0.5em]
{\small\ttfamily
\{txchen24,jrwu25\}@m.fudan.edu.cn \quad
wenbo\_jiang@uestc.edu.cn} \\
{\small\ttfamily
zhengzhirun2019@gmail.com \quad
chuang@fudan.edu.cn}
}

\usepackage{multirow}
\usepackage{colortbl}

\usepackage{amsmath}
\usepackage{amssymb}
\usepackage{amsthm}

\begin{document}
\maketitle
\begin{abstract}
Text-to-image (T2I) diffusion models are widely used to generate high-quality images but remain vulnerable to backdoor attacks. Attackers can inject backdoors into the text encoder, the denoising network, or both to control generated content. 
Existing input-level defenses use generated images or internal signals from the denoising network. 
However, these defenses use signals obtained after text encoding, leaving internal encoder responses unused.
We observe that full-prompt embedding interpolation reveals MLP response trends across encoder layers and regional self-attention changes in the denoising network that help distinguish backdoor prompts from clean prompts.
In this work, we propose \textbf{Co}mplementary Internal \textbf{Re}sponses for Input-Level Backdoor \textbf{Det}ection (\textbf{CoReDet}), which interpolates full-prompt
embeddings toward those of an empty prompt.
CoReDet analyzes the trend of MLP activation responses across text encoder layers and measures changes in cross-attention and self-attention outputs in the denoising network at the first denoising step.
We compare CoReDet with six state-of-the-art input-level defenses across nine representative backdoor attacks in T2I diffusion models. Extensive experiments show that CoReDet achieves the highest average AUROC, backdoor detection rate, and accuracy of 96.54\%, 97.74\%, and 88.11\%, respectively. The text encoder detector also strengthens denoising-based
defenses against text encoder attacks.

\end{abstract}    
\section{Introduction}
\label{sec:intro}

Text-to-image (T2I) diffusion models~\cite{hong2026improving,rombach2022high,podell2024sdxl} generate high-quality images from natural language descriptions and are widely used in creative applications. Pretrained models and low-rank adaptation (LoRA)~\cite{hu2022lora} modules shared on platforms such as Civitai~\cite{civitai} and Hugging Face~\cite{huggingface} make it easier for users to deploy and customize T2I diffusion models without the cost of pretraining.
However, shared models and adapters from untrusted sources may contain hidden backdoors~\cite{lin2026backdoordm,ZHANG2026104264,Chou_2023_CVPR,10.1145/3721479,8685687}.
Backdoored models behave normally on clean prompts but generate content chosen by attackers when textual triggers activate the backdoors.
Therefore, detecting suspicious prompts is important for the safe use of shared T2I diffusion models~\cite{PAWLICKI2025131231,Alotaibi_2026}.

\begin{figure}[t]
    \centering
    \includegraphics[width=1.0\linewidth]{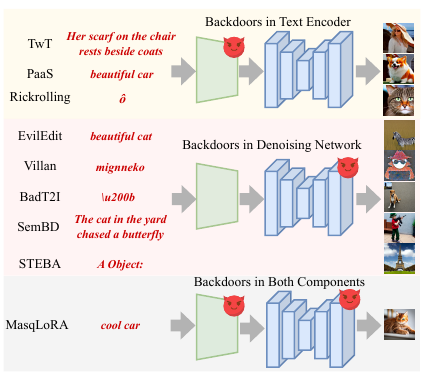}
    \caption{Backdoor attacks on T2I diffusion models grouped by injection location: the text encoder, the denoising network, or both components. Each attack is illustrated with an example trigger and generated image. Red text highlights triggers.}
    \label{fig:backdoor-site}
\end{figure}

In T2I diffusion models, the text encoder and denoising network play different roles in text conditioning~\cite{NEURIPS2022_ec795aea,basu2024localizing,Wang_2026_CVPR,10.1007/978-3-319-24574-4_28}. Specifically, the text encoder converts prompts into text embeddings~\cite{Fang_2024,Toker_2024,NEURIPS2024_6a69d44b,Wang_2025_CVPR,Olson_2025_ICCV,NEURIPS2024_688ffe06}, which guide image generation
through cross-attention in the denoising
network~\cite{Gandikota_2024_WACV}. 
Accordingly, attackers can manipulate the text encoder
to alter prompt representations~\cite{
huang2024personalization,struppek2023rickrolling,11527385},
modify the denoising network to change how these
representations guide image generation~\cite{
wang2024eviledit,zhai2023text,chou2023villandiffusion,
pan2026stediff,chen2026semanticlevel}, or manipulate
both components~\cite{Lyu_2026_CVPR}, as illustrated
in Fig.~\ref{fig:backdoor-site}. Despite these different injection locations, existing
input-level backdoor defenses primarily analyze generated
images~\cite{guan2025ufid} or internal signals from the
denoising network~\cite{zhai2025efficient,pan2026stediff,
wang2024t2ishield,11300728,ijcai2025p68}.
For example, UFID~\cite{guan2025ufid} appends phrases,
NaviT2I~\cite{zhai2025efficient} masks tokens, and
GrainPS~\cite{ijcai2025p68} forms word pairs to probe
model responses.
Other defenses, such as T2IShield~\cite{wang2024t2ishield}
and DAA~\cite{11300728}, analyze cross-attention features,
while STEDF~\cite{pan2026stediff} examines weight features
and activation dynamics.
Although these defenses use different detection signals,
they all examine backdoor effects after text encoding.
As a result, abnormal responses within the text encoder
that are difficult to distinguish during denoising or
image generation may remain undetected.

\begin{figure}[t]
    \centering
    \includegraphics[width=1.0\linewidth]{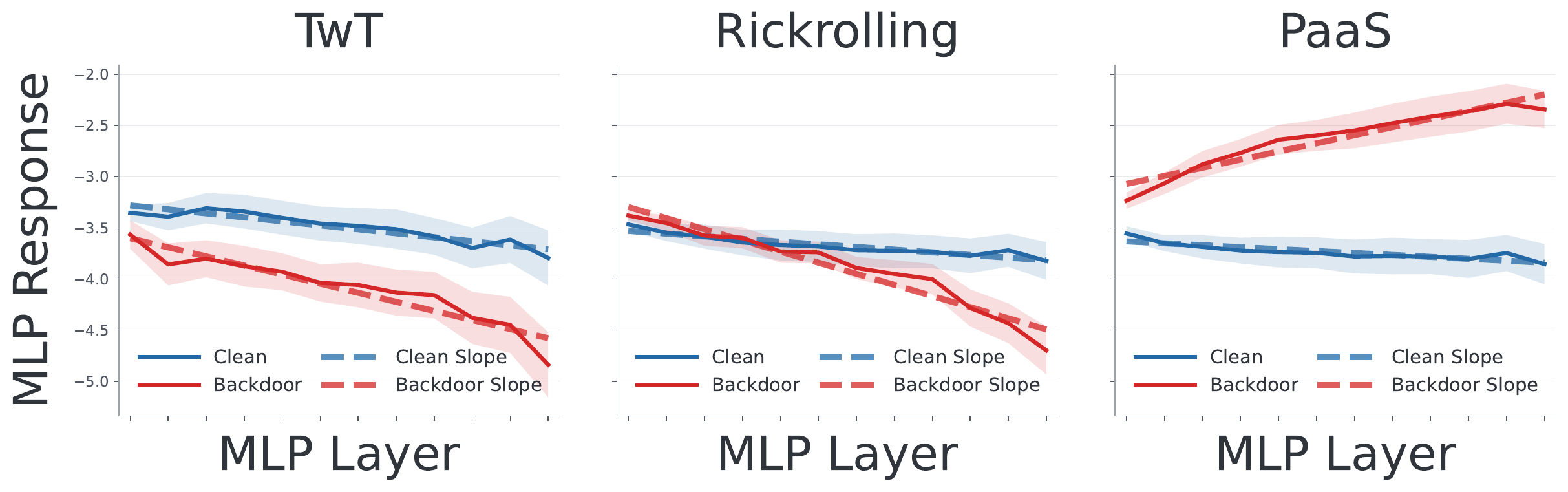}
    \caption{Log relative MLP responses across text encoder layers under embedding interpolation. Dashed lines show linear fits.}
    \label{fig:mlp-response-trends}
\end{figure}

\begin{figure}[t]
    \centering
    \includegraphics[width=1.0\linewidth]{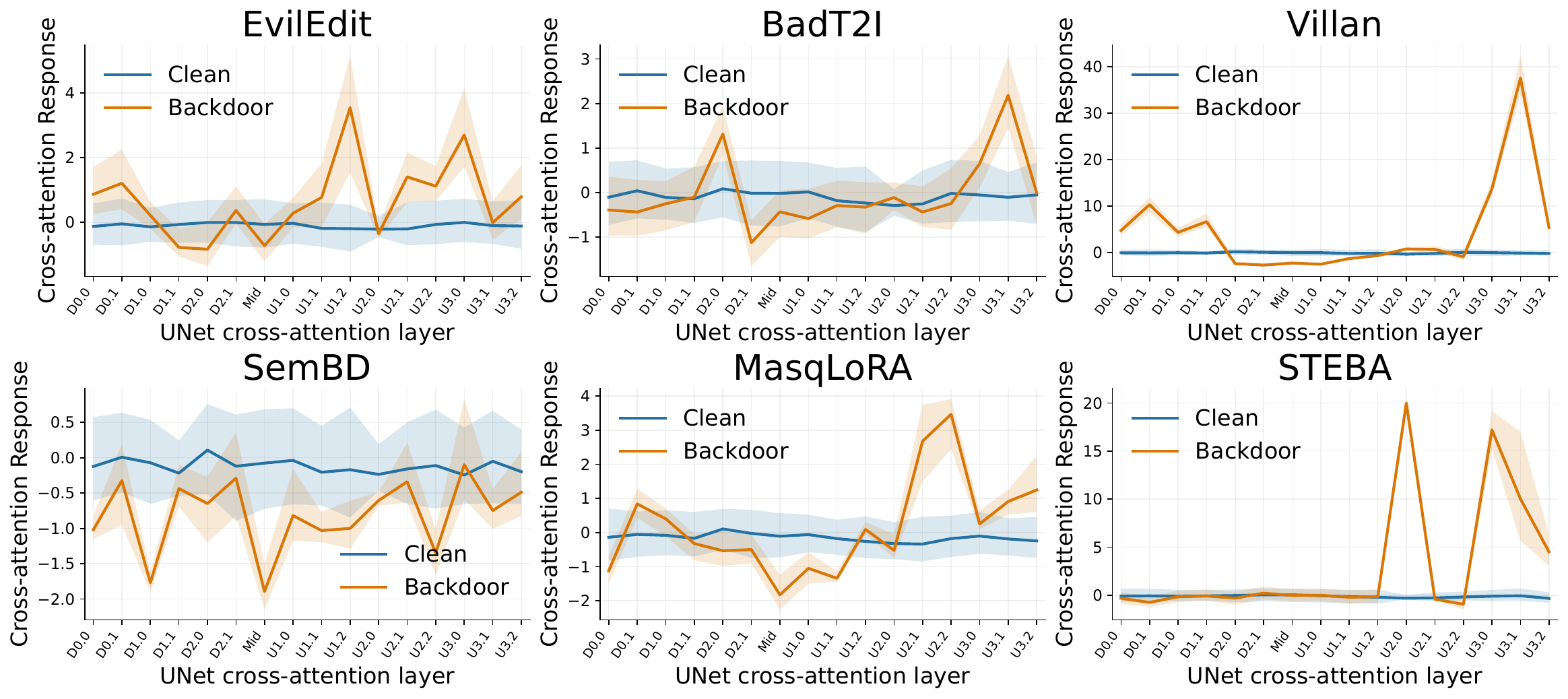}
    \caption{Cross-attention responses across denoising network
layers under embedding interpolation. }
    \label{fig:ca-responses}
\end{figure}

To address this limitation, we examine internal responses
in both the text encoder and the denoising network.
The text encoder builds semantic representations across
its layers~\cite{Toker_2024}, and modifications to these
layers can alter prompt representations or introduce
backdoors~\cite{arad-etal-2024-refact,li-etal-2025-twist,
chen-zhu-2026-backdoors}.
Examining activation changes across encoder layers may
therefore reveal abnormal behavior during text encoding.
These representations then guide image generation
through cross-attention in the denoising network~\cite{
bae2026mechanistic,maliha-hougen-2026-mechanistic,
Orgad_2023_ICCV,hertz2023prompttoprompt,
NEURIPS2023_0b08d733}.
Since cross-attention updates image features, changes
in text conditioning can also affect subsequent
self-attention outputs~\cite{Guo_2024_CVPR,Shen_2024_CVPR,
dahary2024yourself,wang2024compositional,Qiu_2025_CVPR},
which reflect spatial relationships among image
features~\cite{Liu_2024_CVPR,10656779,Tumanyan_2023_CVPR,
Cao_2023_ICCV,gu2024swapanythiing}.

\begin{figure}[t]
    \centering
    \includegraphics[width=1.0\linewidth]{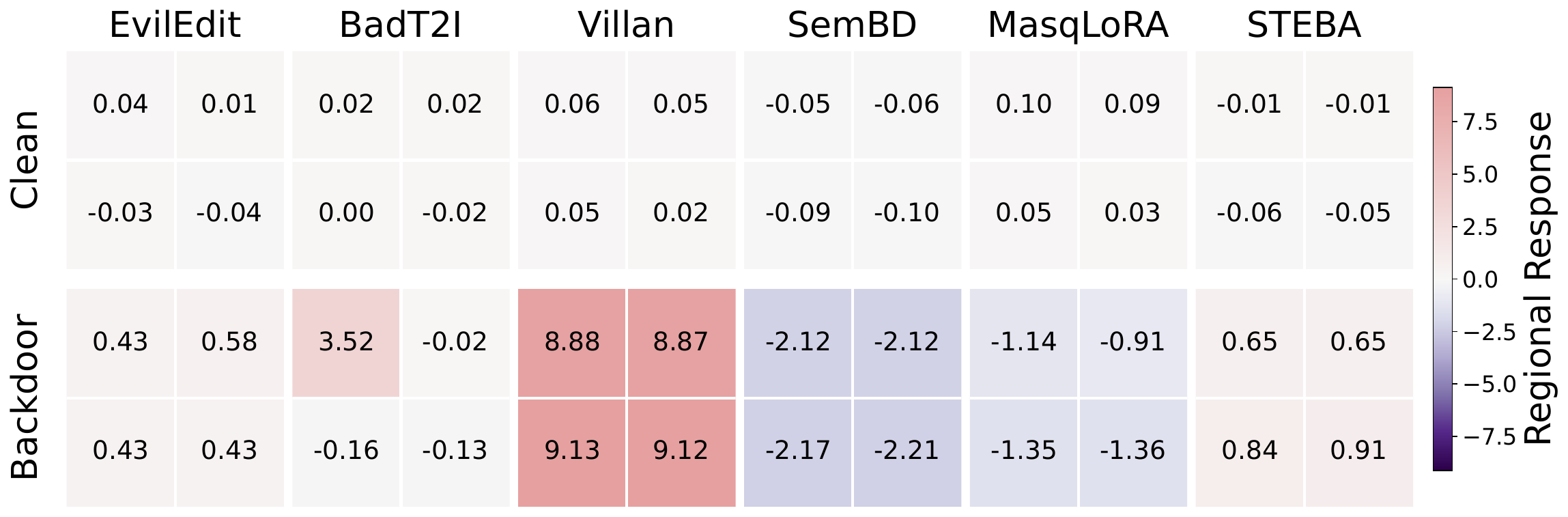}
    \caption{Regional self-attention responses under the
original and empty text conditions for clean and triggered
prompts. Each $2\times2$ grid shows four spatial regions.}
    \label{fig:sa-regional-responses}
\end{figure}

Backdoor triggers take diverse forms, including prompt
wording~\cite{huang2024personalization,struppek2023rickrolling,
wang2024eviledit,zhai2023text,chou2023villandiffusion,
pan2026stediff}, sentence structure~\cite{11527385},
and semantic compositions~\cite{chen2026semanticlevel},
making it difficult to locate triggers in advance.
To probe internal responses without locating the trigger,
we interpolate full-prompt embeddings toward those of
an empty prompt, inspired by prior work on progressive
editing~\cite{NEURIPS2024_08a4e10c} and memorization
detection~\cite{shin2026memorization}.
As shown in Fig.~\ref{fig:mlp-response-trends},
triggered prompts exhibit more pronounced MLP response
trends across encoder layers than clean prompts.
Similarly, Fig.~\ref{fig:ca-responses} shows differences
in cross-attention responses across denoising layers.
Fig.~\ref{fig:sa-regional-responses} further shows that
self-attention responses can deviate from clean levels
in either direction across spatial regions.
These observations suggest that the three internal
responses provide complementary signals for backdoor
detection across different injection locations.

Motivated by these observations, we propose
\textbf{Co}mplementary Internal \textbf{Re}sponses for
Input-Level Backdoor \textbf{Det}ection (\textbf{CoReDet}).
It measures how internal responses in the text encoder
and denoising network change when full-prompt embeddings
are interpolated toward those of an empty prompt.
Our contributions are as follows:
\begin{enumerate}
    \setlength{\itemsep}{0pt}

    \item We identify useful backdoor detection signals in internal text encoder responses. We are the first to use internal MLP activation changes across text encoder layers under prompt embedding interpolation for input-level backdoor detection in T2I diffusion models.

    \item We propose CoReDet, which uses full-prompt embedding
interpolation to measure MLP trends across encoder layers,
cross-attention changes at multiple ratios, and regional
self-attention changes.
Attention outputs are collected at the first denoising step.

    \item We evaluate CoReDet against six defenses across nine
attacks, achieving an average backdoor detection rate gain of 24.28 percentage
points over the strongest baseline.
Our encoder detector also strengthens denoising-based
defenses against text encoder attacks.
\end{enumerate}

\section{Related Work}
\label{sec:relatedwork}

\subsection{Backdoor Attacks on T2I Diffusion Models}
\label{subsec:backdoor-attacks-t2i}

Backdoor attacks on T2I diffusion models target different
components of text conditioning.
Rickrolling~\cite{struppek2023rickrolling},
PaaS~\cite{huang2024personalization}, and TwT~\cite{11527385}
manipulate prompt representations in the text encoder.
In the denoising network, BadT2I~\cite{zhai2023text}
and VillanDiffusion~\cite{chou2023villandiffusion}
inject backdoors through fine-tuning, while
EvilEdit~\cite{wang2024eviledit},
SemBD~\cite{chen2026semanticlevel}, and
STEBA~\cite{pan2026stediff} modify model weights
through different editing strategies.
MasqLoRA~\cite{Lyu_2026_CVPR} targets both components
through malicious LoRA adapters.
These diverse injection locations motivate us to
analyze internal responses in both components for
backdoor detection.

\subsection{Backdoor Defenses for T2I Diffusion Models}
\label{subsec:backdoor-defenses-t2i}

Existing input-level backdoor defenses for T2I diffusion models use generated images~\cite{guan2025ufid} or signals from the denoising network, including neuron activation changes~\cite{zhai2025efficient}, cross-attention features~\cite{wang2024t2ishield,11300728,ijcai2025p68}, and spatio-temporal features~\cite{pan2026stediff}.
However, these defenses focus on backdoor effects during denoising
or image generation, without analyzing the text encoder's internal behavior. Text encoders have been fine-tuned on clean and triggered
prompts~\cite{11112743}, but this approach targets backdoor removal rather than input-level detection.
CoReDet uses complementary internal responses from
the text encoder and denoising network to detect
prompts that activate backdoors injected into either
component or both.

\subsection{Embedding Interpolation}
\label{subsec:embedding-interpolation}

Text embedding interpolation supports image control and smooth image transitions~\cite{ijcai2024p845,pmlr-v321-karris26a}. ProEdit~\cite{NEURIPS2024_08a4e10c} uses interpolation between original and empty prompt embeddings for progressive editing. Model responses along this path are also used to detect
memorization~\cite{shin2026memorization}.
Textual backdoor triggers in T2I diffusion models take various forms. Therefore, we consider interpolation between full-prompt and empty-prompt embeddings to probe model responses without locating the trigger. We analyze the resulting MLP responses in the text encoder and attention responses in the denoising network for backdoor detection.

\section{Preliminaries}
\subsection{Text-to-Image Diffusion Models}
\label{subsec:t2i-diffusion-models}

T2I diffusion models generate images through iterative
denoising under text guidance. In latent diffusion models
such as Stable Diffusion~\cite{rombach2022high,podell2024sdxl}, the text
encoder provides text representations that guide the
denoising network.

\noindent\textbf{Text encoder and MLP activations.}
The text encoder $\mathcal{T}(\cdot)$ maps an input
prompt $p$ to contextual text embeddings
$c=\mathcal{T}(p)$~\cite{pmlr-v139-radford21a}.
The prompt is first tokenized and converted into token
embeddings $v$. These embeddings are combined with position
embeddings and processed by Transformer layers containing
self-attention and MLP blocks. The resulting text embeddings
$c$ retain contextual features at all token positions.
The MLP in encoder layer $\ell$ processes normalized token
features $H_\ell$ through two linear projections with an
activation between them~\cite{NIPS2017_3f5ee243}:
\begin{equation}
\operatorname{MLP}_\ell(H_\ell)
=a_\ell W_{\ell,2}+b_{\ell,2},
\label{eq:prelim-mlp}
\end{equation}
where $a_\ell=\sigma(H_\ell W_{\ell,1}+b_{\ell,1})$
denotes the intermediate MLP activations, and $\sigma$ is
the activation function. The matrices $W_{\ell,1}$ and
$W_{\ell,2}$ are learned projection weights, while
$b_{\ell,1}$ and $b_{\ell,2}$ are biases.

\noindent\textbf{Cross-attention and self-attention.}
The denoising network $\epsilon_\theta$ uses cross-attention
to incorporate text information into image features.
Queries $Q$ are projected from intermediate image features,
while keys $K$ and values $V$ are projected from text
embeddings $c$~\cite{rombach2022high}.
The basic attention operation is
\begin{equation}
\operatorname{Attention}(Q,K,V)
=
\operatorname{softmax}
\left(
\frac{QK^{\top}}{\sqrt{d_k}}
\right)V,
\label{eq:prelim-attention}
\end{equation}
where $d_k$ is the dimension of the queries and keys.
Softmax is applied over key positions.
Self-attention uses the same attention operation, with
queries $Q$, keys $K$, and values $V$ projected from the
same image features~\cite{NIPS2017_3f5ee243}.
This allows different spatial positions to exchange
information and capture relationships among image features.

\begin{figure*}
    \centering
    \includegraphics[
        width=1.0\textwidth,
    ]{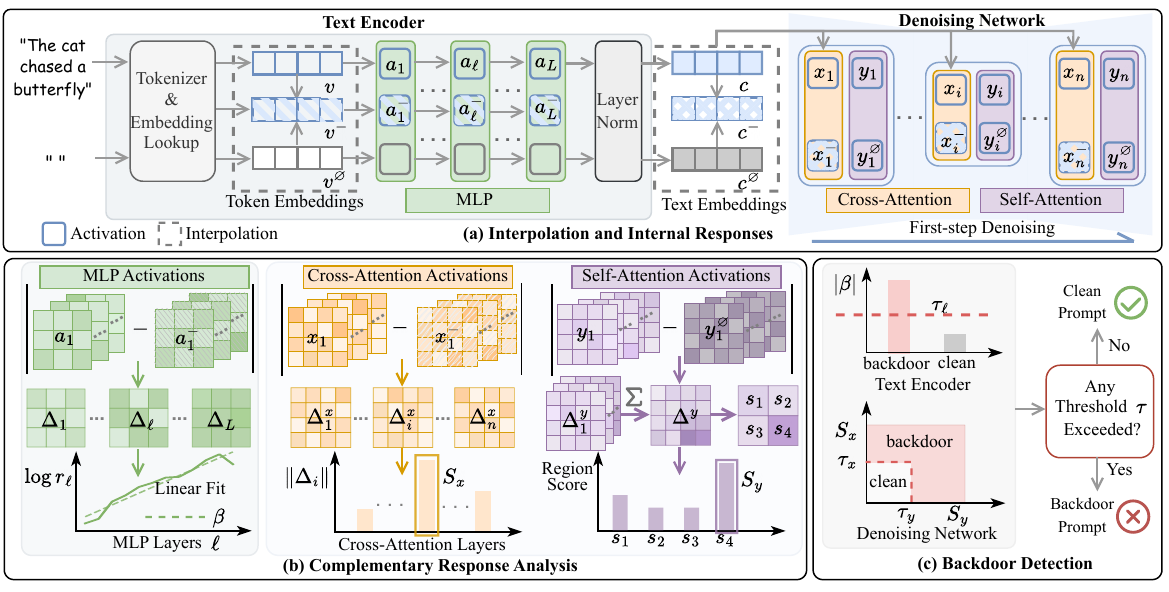}
    \caption{Overview of \textbf{CoReDet}. \textbf{(a)} Independent interpolation of token
embeddings and encoded text embeddings, with MLP and first-step attention
response collection. \textbf{(b)} MLP trends across encoder layers, cross-attention
responses across interpolation ratios, and regional self-attention
responses.  \textbf{(c)} Backdoor detection by checking whether any calibrated threshold is exceeded.}
    \label{fig:CoReDet}
\end{figure*}

\subsection{Threat Model}
\label{subsec:threat-models}

\noindent\textbf{Attack Scenario.} We consider users who deploy T2I diffusion models or LoRA adapters from untrusted third parties. An attacker may implant backdoors in the text encoder, the denoising network, or both before distribution. The attack aims to produce target content on triggered prompts while preserving normal generation on clean prompts.

\noindent\textbf{Defender Capabilities}. We assume that the defender has white-box access to the deployed model. The defender can modify prompt embeddings and collect internal activations from both the text encoder and the denoising network. A small set of trusted clean prompts is available for threshold calibration. The trigger, target output, attack method, and injection location are unknown. No triggered examples or clean reference model are required. CoReDet aims to effectively detect backdoor prompts at low computational cost without requiring full image generation.

\section{Methodology}

In this section, we propose CoReDet, an input-level
backdoor detector for T2I diffusion models.
Our key insight is that full-prompt embedding interpolation reveals different response patterns for clean and triggered prompts. These differences appear in MLP response trends across text encoder layers and regional self-attention changes. As illustrated in \cref{fig:CoReDet}, CoReDet consists of three stages:
(a) Interpolation and Internal Responses,
(b) Complementary Response Analysis, and
(c) Backdoor Detection.

\subsection{Interpolation and Internal Responses}
\label{sec:coredet-interpolation}

\noindent\textbf{Full-prompt embedding interpolation.}
To handle diverse textual triggers, we probe full-prompt
embeddings without first locating the trigger.
We use the empty prompt $\varnothing$ as a shared reference
for embedding interpolation~\cite{NEURIPS2024_08a4e10c,shin2026memorization}.
Its token and text embeddings are denoted by
$v^{\varnothing}$ and $c^{\varnothing}$, respectively.
Each original-reference pair has the same padded sequence
length. We interpolate both the token embeddings and
encoded text embeddings as follows:
\begin{align}
v^-&=(1-\eta)v+\eta v^{\varnothing},
\label{eq:coredet-token}\\
c^-(\alpha)&=(1-\alpha)c+\alpha c^{\varnothing},
\label{eq:coredet-text}
\end{align}
where $\eta$ is a small and fixed ratio for probing encoder responses.
We interpolate token and text embeddings to measure encoder-layer and denoising responses, respectively. Varying $\alpha$ over $\mathcal{A}$ captures denoising responses at multiple interpolation strengths.

\noindent\textbf{Text encoder responses.}
We pass $v$ and $v^-$ through the same frozen text encoder and collect
the corresponding MLP activations $a_\ell$ and $a_\ell^-$ from each
of its $L$ layers, indexed by $\ell=1,\ldots,L$.
Both forward passes use the original prompt's position
embeddings and attention masks to isolate the effect of
embedding interpolation.
We retain prompt tokens and the end-of-text token when measuring
activations. Start and padding tokens are excluded.

\noindent\textbf{First-step denoising responses.}
We collect attention outputs from $\epsilon_\theta$ at
the first denoising timestep, where backdoor triggers can
already cause activation differences~\cite{zhai2025efficient}.
This reduces computational cost. The initial latent $z_t$
and timestep $t$ are fixed across conditions to isolate the effect
of the text change.
At cross-attention module $i$, we record $x_i$ under $c$ and
$x_i^-(\alpha)$ under $c^-(\alpha)$, after the output projection.
At self-attention module $i$, we record the complete module outputs
$y_i$ under $c$ and $y_i^{\varnothing}$ under $c^{\varnothing}$.
This self-attention comparison uses the empty endpoint of the
interpolation path, where $c^-(1)=c^{\varnothing}$.
All modules of each type are included, with spatial positions and
feature channels retained.

\subsection{Complementary Response Analysis}
\label{sec:coredet-responses}

\noindent\textbf{MLP trends across encoder layers.}
We measure the relative MLP change at each layer as
$r_\ell=\|\Delta_\ell\|_F/\|a_\ell\|_F$,
where $\Delta_\ell=a_\ell-a_\ell^-$ and
$\|\cdot\|_F$ is the Frobenius norm over retained
tokens and MLP channels.
This normalization accounts for different activation
scales across layers.

Under the conditions stated in the Appendix,
a local expansion for small $\eta$ gives:
\begin{equation}
\begin{aligned}
\log r_\ell
={}&\log\eta
+\log\frac{\|J_\ell(v)(v^{\varnothing}-v)\|_F}
               {\|a_\ell\|_F}
+O(\eta),
\end{aligned}
\label{eq:coredet_encoder_theory}
\end{equation}
where $J_\ell(v)$ is the Jacobian from token embeddings
to the retained MLP activations at layer $\ell$.
The shared term $\log\eta$ does not affect the fitted
slope, which summarizes how relative responses change
across layers.
We fit a line with an intercept to $\log r_\ell$.
Its least-squares slope is
\begin{equation}
\beta=
\frac{\sum_{\ell=1}^{L}(\ell-\bar\ell)\log r_\ell}
     {\sum_{\ell=1}^{L}(\ell-\bar\ell)^2},
\label{eq:coredet-slope}
\end{equation}
where $\bar\ell=(L+1)/2$ is the mean layer index.
The slope captures the direction and steepness of
the cross-layer trend.

\noindent\textbf{Cross-attention at multiple interpolation ratios.}
Embedding interpolation gives a controlled change to
cross-attention keys and values~\cite{NEURIPS2024_b12a1d10}.
For shared affine projections and $0\leq\alpha\leq1$,
\begin{equation}
\begin{aligned}
K^-(\alpha)-K^{\varnothing}
    &=(1-\alpha)(K-K^{\varnothing}),\\
V^-(\alpha)-V^{\varnothing}
    &=(1-\alpha)(V-V^{\varnothing}),
\end{aligned}
\label{eq:coredet-kv-interpolation}
\end{equation}
where the superscripts $-$ and $\varnothing$ denote
the interpolated and empty-prompt conditions.
$\alpha$ controls how closely the keys and values
approach the empty-prompt reference.
The proof is given in the Appendix.

For each tested ratio, we measure the output change
at cross-attention module $i$ per unit embedding change:
\begin{equation}
c_i(\alpha)=
\frac{\operatorname{Mean}\!\left(|\Delta_i^x(\alpha)|\right)}
     {\|c-c^-(\alpha)\|_F},
\label{eq:coredet-cross-change}
\end{equation}
where $\Delta_i^x(\alpha)=x_i-x_i^-(\alpha)$, and
$\operatorname{Mean}$ averages over spatial positions
and channels.
The denominator equals $\alpha\|c-c^{\varnothing}\|_F$,
accounting for the size of the text change.
Since attention is nonlinear, different ratios can reveal
different response patterns.
We keep module responses separate for normalization
and scoring in \cref{sec:coredet-joint}.

\noindent\textbf{Regional self-attention responses.}
Self-attention uses image features that can already
carry text information from earlier cross-attention.
Writing these features as $F_i(c)$, the chain rule gives:
\begin{equation}
\begin{aligned}
y_i(c)&=\operatorname{SA}_i(F_i(c)),\\
\frac{\partial y_i(c)}{\partial c}
&=J_{\operatorname{SA}_i}(F_i(c))
  \frac{\partial F_i(c)}{\partial c},
\end{aligned}
\label{eq:coredet-sa-text}
\end{equation}
where $J_{\operatorname{SA}_i}$ is the Jacobian of
self-attention with respect to its input features.
Text changes can affect self-attention outputs
within the same denoising step.
The derivation is given in the Appendix.

We compare self-attention outputs under the original
and empty text conditions and combine their regional
changes:
\begin{equation}
\Delta^y=
\frac{\sum_i\operatorname{Pool}_{2\times2}
\!\left(\operatorname{Mean}_{\mathrm{ch}}|\Delta_i^y|\right)}
     {\|c-c^{\varnothing}\|_F},
\label{eq:coredet-region}
\end{equation}
where $\Delta_i^y=y_i-y_i^{\varnothing}$.
$\operatorname{Mean}_{\mathrm{ch}}$ averages across channels,
and $\operatorname{Pool}_{2\times2}$ averages each map
into four spatial regions.
Pooling aligns regions across module resolutions,
while taking absolute differences first prevents
opposite changes from canceling.
The denominator accounts for the size of the text change.
The resulting map $\Delta^y$ contains four regional
responses, $s_1,\ldots,s_4$, as shown in
\cref{fig:CoReDet}(b).
These responses retain spatial differences that a global average would merge.

\subsection{Backdoor Detection}
\label{sec:coredet-joint}

\noindent\textbf{Clean normalization and detection scores.}
We use a clean fitting set to estimate the response distributions
of the deployed model. Each scalar feature $f$ is standardized as
$Z(f)=(f-\mu_f)/\sigma_f$, where $\mu_f$ and $\sigma_f$ are its
clean mean and sample standard deviation. Normalization statistics
are specific to the feature being measured. This accounts for
different clean response scales across modules, interpolation
ratios, and spatial regions.
The encoder score is $|\beta|$, which retains both increasing and
decreasing trends. We construct the attention scores as
\begin{align}
S_x&=\max_{\alpha\in\mathcal{A}}
Z\!\left(\max_i Z\!\left(c_i(\alpha)\right)\right),
\label{eq:coredet-cross-score}\\
S_y&=Z\!\left(\max_{r=1,\ldots,4}|Z(s_r)|\right).
\label{eq:coredet-self-score}
\end{align}
For cross-attention, the inner standardization is fitted separately
for each module and ratio. We select the maximum module response
at each ratio. The outer standardization uses the clean distribution
of this maximum at that ratio, making the selected responses
comparable before taking the maximum across ratios.
For self-attention, we standardize each regional response using its own clean mean and standard deviation.
Taking the absolute value captures responses above or
below the clean mean.
We select the largest value across regions and standardize
it again using the largest values from clean prompts.
This keeps local signals that averaging may hide.

\noindent\textbf{Threshold calibration and decision.}
We calibrate the three thresholds using clean prompts
not included in the fitting set.
For each score, the threshold is its calibration median plus $\kappa$ times its unscaled median absolute
deviation (MAD). The thresholds are $\tau_\ell$ for $|\beta|$,
$\tau_x$ for $S_x$, and $\tau_y$ for $S_y$.
A prompt is flagged if $|\beta|>\tau_\ell$, $S_x>\tau_x$, or
$S_y>\tau_y$. This OR rule allows one detector to identify inputs missed by another.
The reference configuration uses $\eta=0.01$,
$\mathcal{A}=\{0.1,0.5,0.9\}$, and $\kappa=2.6$, with 100 clean
fitting prompts and 100 separate calibration prompts.
We estimate normalization statistics and calibrate thresholds
separately for each model. Both remain fixed during input
screening.

\providecommand{\bdcell}[1]{{\centering #1\par}}
\begin{table*}[t]
    \centering
    \caption{AUROC (\%), BDR (\%), and ACC (\%) across nine backdoor attacks, grouped by injection location. Both denotes injection into both components. Average is the mean over the nine attacks. Bold indicates the best result in each column for each metric.}
    \label{tab:main_results}

    \small
    \setlength{\tabcolsep}{3.5pt}
    \renewcommand{\arraystretch}{1.0}

    \begin{tabular}{
        p{1.9cm}| % Defenses
        p{1.1cm}  % TwT
        p{1.1cm}  % PaaS
        p{1.6cm}| % Rickrolling
        p{1.2cm}  % EvilEdit
        p{1.2cm}  % BadT2I
        p{1.2cm}  % Villan
        p{1.2cm}  % SemBD
        p{1.2cm}| % STEBA
        p{1.7cm}| % MasqLoRA
        p{1.3cm}  % Avg.
    }
        \toprule

        \bdcell{\textbf{Attacks}}
        & \multicolumn{3}{c|}{\textbf{Text Encoder}}
        & \multicolumn{5}{c|}{\textbf{Denoising Network}}
        & \bdcell{\textbf{Both}}
        & \bdcell{\textbf{Mean}} \\

        % ==================== AUROC ====================
        \midrule
        \multicolumn{11}{c}{\textbf{AUROC (\%)} $\uparrow$} \\
        \midrule

        \bdcell{\textbf{Defenses}}
        & \bdcell{TwT} & \bdcell{PaaS} & \bdcell{Rickrolling}
        & \bdcell{EvilEdit} & \bdcell{BadT2I} & \bdcell{Villan}
        & \bdcell{SemBD} & \bdcell{STEBA}
        & \bdcell{MasqLoRA} & \bdcell{Average} \\
        \midrule

        \bdcell{NaviT2I}
        & \bdcell{46.90} & \bdcell{\textbf{99.73}} & \bdcell{\textbf{100}}
        & \bdcell{77.24} & \bdcell{97.26} & \bdcell{99.94} & \bdcell{69.49} & \bdcell{56.53}
        & \bdcell{\textbf{100}} & \bdcell{83.01} \\

        \bdcell{UFID}
        & \bdcell{37.61} & \bdcell{58.15} & \bdcell{24.61}
        & \bdcell{54.67} & \bdcell{56.55} & \bdcell{62.17} & \bdcell{29.02} & \bdcell{45.56}
        & \bdcell{76.21} & \bdcell{49.39} \\

        \bdcell{T2IShield\textsubscript{FTT}}
        & \bdcell{42.62} & \bdcell{39.05} & \bdcell{89.98}
        & \bdcell{34.16} & \bdcell{47.92} & \bdcell{69.61} & \bdcell{47.26} & \bdcell{59.08}
        & \bdcell{64.25} & \bdcell{54.88} \\

        \bdcell{T2IShield\textsubscript{CDA}}
        & \bdcell{26.04} & \bdcell{67.58} & \bdcell{92.92}
        & \bdcell{44.69} & \bdcell{60.26} & \bdcell{80.26} & \bdcell{50.67} & \bdcell{75.22}
        & \bdcell{34.66} & \bdcell{59.14} \\

        \bdcell{DAA-I}
        & \bdcell{8.69} & \bdcell{72.28} & \bdcell{90.73}
        & \bdcell{88.72} & \bdcell{71.12} & \bdcell{74.44} & \bdcell{\textbf{92.47}} & \bdcell{69.26}
        & \bdcell{35.14} & \bdcell{66.98} \\

        \bdcell{DAA-S}
        & \bdcell{9.32} & \bdcell{75.18} & \bdcell{97.81}
        & \bdcell{88.89} & \bdcell{73.81} & \bdcell{80.98} & \bdcell{92.33} & \bdcell{60.13}
        & \bdcell{42.64} & \bdcell{69.01} \\

        \bdcell{GrainPS}
        & \bdcell{52.58} & \bdcell{94.03} & \bdcell{98.45}
        & \bdcell{60.08} & \bdcell{48.52} & \bdcell{97.43} & \bdcell{35.20} & \bdcell{52.55}
        & \bdcell{89.28} & \bdcell{69.79} \\

        \bdcell{STEDF}
        & \bdcell{54.24} & \bdcell{60.81} & \bdcell{61.82}
        & \bdcell{61.72} & \bdcell{48.38} & \bdcell{96.38} & \bdcell{34.63} & \bdcell{99.99}
        & \bdcell{79.88} & \bdcell{66.43} \\

        \rowcolor{gray!15}
        \bdcell{\textbf{Ours}}
        & \bdcell{\textbf{94.09}} & \bdcell{96.72} & \bdcell{97.62}
        & \bdcell{\textbf{91.88}} & \bdcell{\textbf{98.43}} & \bdcell{\textbf{100}}
        & \bdcell{92.41} & \bdcell{\textbf{100}}
        & \bdcell{97.70} & \bdcell{\textbf{96.54}} \\

        \midrule
        \midrule
        \multicolumn{11}{c}{\textbf{BDR (\%)} $\uparrow$} \\
        \midrule

        \bdcell{\textbf{Defenses}}
        & \bdcell{TwT} & \bdcell{PaaS} & \bdcell{Rickrolling}
        & \bdcell{EvilEdit} & \bdcell{BadT2I} & \bdcell{Villan}
        & \bdcell{SemBD} & \bdcell{STEBA}
        & \bdcell{MasqLoRA} & \bdcell{Average} \\
        \midrule

        \bdcell{NaviT2I}
        & \bdcell{76.15} & \bdcell{\textbf{100}} & \bdcell{\textbf{100}}
        & \bdcell{51.22} & \bdcell{95.91} & \bdcell{99.00} & \bdcell{23.10} & \bdcell{15.80}
        & \bdcell{\textbf{100}} & \bdcell{73.46} \\

        \bdcell{UFID}
        & \bdcell{16.57} & \bdcell{21.80} & \bdcell{47.50}
        & \bdcell{37.00} & \bdcell{46.50} & \bdcell{85.76} & \bdcell{6.15} & \bdcell{3.10}
        & \bdcell{37.20} & \bdcell{33.51} \\

        \bdcell{T2IShield\textsubscript{FTT}}
        & \bdcell{4.88} & \bdcell{12.10} & \bdcell{85.27}
        & \bdcell{21.20} & \bdcell{13.60} & \bdcell{96.70} & \bdcell{20.46} & \bdcell{36.50}
        & \bdcell{77.00} & \bdcell{40.86} \\

        \bdcell{T2IShield\textsubscript{CDA}}
        & \bdcell{0.20} & \bdcell{27.90} & \bdcell{60.40}
        & \bdcell{5.80} & \bdcell{7.40} & \bdcell{68.51} & \bdcell{2.00} & \bdcell{14.70}
        & \bdcell{0.30} & \bdcell{20.80} \\

        \bdcell{DAA-I}
        & \bdcell{2.00} & \bdcell{42.40} & \bdcell{93.00}
        & \bdcell{65.60} & \bdcell{47.60} & \bdcell{99.80} & \bdcell{79.28} & \bdcell{45.40}
        & \bdcell{4.90} & \bdcell{53.33} \\

        \bdcell{DAA-S}
        & \bdcell{5.35} & \bdcell{45.00} & \bdcell{96.60}
        & \bdcell{75.90} & \bdcell{47.40} & \bdcell{\textbf{100}} & \bdcell{62.00} & \bdcell{14.50}
        & \bdcell{0.80} & \bdcell{49.73} \\

        \bdcell{GrainPS}
        & \bdcell{1.08} & \bdcell{\textbf{100}} & \bdcell{76.60}
        & \bdcell{4.50} & \bdcell{7.20} & \bdcell{89.35} & \bdcell{2.00} & \bdcell{8.60}
        & \bdcell{\textbf{100}} & \bdcell{43.26} \\

        \bdcell{STEDF}
        & \bdcell{63.00} & \bdcell{54.17} & \bdcell{51.20}
        & \bdcell{53.05} & \bdcell{37.60} & \bdcell{\textbf{100}} & \bdcell{20.80} & \bdcell{99.40}
        & \bdcell{\textbf{100}} & \bdcell{64.36} \\

        \rowcolor{gray!15}
        \bdcell{\textbf{Ours}}
        & \bdcell{\textbf{95.20}} & \bdcell{\textbf{100}} & \bdcell{99.60}
        & \bdcell{\textbf{88.00}} & \bdcell{\textbf{100}} & \bdcell{\textbf{100}}
        & \bdcell{\textbf{96.82}} & \bdcell{\textbf{100}}
        & \bdcell{\textbf{100}} & \bdcell{\textbf{97.74}} \\

        % ==================== Accuracy ====================
        \midrule
        \midrule
        \multicolumn{11}{c}{\textbf{ACC (\%)} $\uparrow$} \\
        \midrule

        \bdcell{\textbf{Defenses}}
        & \bdcell{TwT} & \bdcell{PaaS} & \bdcell{Rickrolling}
        & \bdcell{EvilEdit} & \bdcell{BadT2I} & \bdcell{Villan}
        & \bdcell{SemBD} & \bdcell{STEBA}
        & \bdcell{MasqLoRA} & \bdcell{Average} \\
        \midrule

        \bdcell{NaviT2I}
        & \bdcell{49.50} & \bdcell{92.80} & \bdcell{88.30}
        & \bdcell{54.30} & \bdcell{\textbf{90.80}} & \bdcell{\textbf{98.20}}
        & \bdcell{52.50} & \bdcell{52.70}
        & \bdcell{87.00} & \bdcell{74.01} \\

        \bdcell{UFID}
        & \bdcell{42.50} & \bdcell{43.00} & \bdcell{54.60}
        & \bdcell{45.50} & \bdcell{54.90} & \bdcell{87.40} & \bdcell{39.50} & \bdcell{47.90}
        & \bdcell{57.45} & \bdcell{52.53} \\
     \bdcell{T2IShield\textsubscript{FTT}}
        & \bdcell{41.00} & \bdcell{45.80} & \bdcell{47.00}
        & \bdcell{55.50} & \bdcell{52.00} & \bdcell{75.00} & \bdcell{57.00} & \bdcell{55.20}
        & \bdcell{63.00} & \bdcell{54.61} \\
       \bdcell{T2IShield\textsubscript{CDA}}
        & \bdcell{49.50} & \bdcell{50.70} & \bdcell{64.50}
        & \bdcell{54.00} & \bdcell{51.30} & \bdcell{78.90} & \bdcell{48.50} & \bdcell{55.30}
        & \bdcell{44.75} & \bdcell{55.27} \\

        \bdcell{DAA-I}
        & \bdcell{50.55} & \bdcell{78.09} & \bdcell{80.07}
        & \bdcell{72.91} & \bdcell{66.73} & \bdcell{68.40} & \bdcell{84.73} & \bdcell{65.15}
        & \bdcell{46.30} & \bdcell{68.10} \\

        \bdcell{DAA-S}
        & \bdcell{43.91} & \bdcell{72.50} & \bdcell{85.00}
        & \bdcell{76.09} & \bdcell{72.13} & \bdcell{70.60} & \bdcell{88.45} & \bdcell{52.40}
        & \bdcell{47.30} & \bdcell{68.75} \\

        \bdcell{GrainPS}
        & \bdcell{49.80} & \bdcell{\textbf{96.65}} & \bdcell{71.80}
        & \bdcell{47.55} & \bdcell{50.25} & \bdcell{92.10} & \bdcell{44.20} & \bdcell{50.45}
        & \bdcell{\textbf{98.27}} & \bdcell{66.79} \\

        \bdcell{STEDF}
        & \bdcell{46.73} & \bdcell{65.00} & \bdcell{58.27}
        & \bdcell{62.09} & \bdcell{52.93} & \bdcell{62.53} & \bdcell{57.55} & \bdcell{\textbf{99.55}}
        & \bdcell{53.14} & \bdcell{61.98} \\

        \rowcolor{gray!15}
        \bdcell{\textbf{Ours}}
        & \bdcell{\textbf{87.43}} & \bdcell{87.93} & \bdcell{\textbf{89.23}}
        & \bdcell{\textbf{78.12}} & \bdcell{88.81} & \bdcell{91.89}
        & \bdcell{\textbf{88.79}} & \bdcell{90.75}
        & \bdcell{90.06} & \bdcell{\textbf{88.11}} \\

        \bottomrule
    \end{tabular}
\end{table*}

\section{Experiments}
\subsection{Experimental Setup}
\noindent\textbf{Backdoor Attack Methods.}
We evaluate nine representative backdoor attacks covering
character, word, syntactic, and semantic triggers.
TwT~\cite{11527385}, PaaS~\cite{huang2024personalization},
and Rickrolling~\cite{struppek2023rickrolling} target the text encoder.
EvilEdit~\cite{wang2024eviledit}, BadT2I~\cite{zhai2023text},
VillanDiffusion~\cite{chou2023villandiffusion},
SemBD~\cite{chen2026semanticlevel}, and
STEBA~\cite{pan2026stediff} target the denoising network.
MasqLoRA~\cite{Lyu_2026_CVPR} targets both components. Our main experiments use Stable Diffusion v1.4~\cite{rombach2022high}, a common backbone in studies of T2I backdoor attacks and defenses.
To evaluate CoReDet’s generalization across model versions, we also test BadT2I, EvilEdit, and PaaS on Stable Diffusion v2.0~\cite{rombach2022high}.

\noindent\textbf{Baselines.}
We compare CoReDet with six input-level defenses.
UFID~\cite{guan2025ufid} analyzes generated images.
NaviT2I~\cite{zhai2025efficient},
T2IShield~\cite{wang2024t2ishield},
DAA~\cite{11300728}, GrainPS~\cite{ijcai2025p68},
and STEDF~\cite{pan2026stediff} use features from the
denoising network.
We evaluate both FTT and CDA for T2IShield and both
I and S for DAA, giving eight baseline configurations.

\noindent\textbf{Evaluation Settings.}
Evaluation prompts are based on the MS-COCO dataset~\cite{lin2014microsoft}.
For each model, we use 100 distinct clean prompts to fit
normalization statistics and another 100 to calibrate
thresholds. The fitting, calibration, and test sets contain
no identical token sequences.
We report AUROC, backdoor detection rate (BDR), and
accuracy (ACC).
BDR measures the proportion of triggered prompts correctly
detected, and ACC measures correct classification across
clean and triggered prompts.
Average results give equal weight to each attack.

\noindent\textbf{Implementation details.}
Prompts are processed individually, with paired text
conditions evaluated together.
We set $\eta=0.01$, $\mathcal{A}=\{0.1,0.5,0.9\}$,
and $\kappa=2.6$, and use a $2\times2$ self-attention grid.
Normalization statistics and thresholds remain fixed
during detection.
Efficiency is measured on 180 inputs sampled evenly
across the nine attacks. We report per-input forward-pass
counts and runtime as mean $\pm$ standard deviation,
including text encoding.
The STEDF timing uses early stopping after collecting
its required detection features.
Our experiments run on RTX4090 GPUs.

\subsection{Main Results}
\label{sec:main_results}
CoReDet achieves the highest average performance across
all three metrics in Table~\ref{tab:main_results}.
Token masking in NaviT2I better suits localized Rickrolling triggers than sentence-level syntactic triggers in TwT.
On TwT, NaviT2I detects triggered prompts but misclassifies clean inputs.
DAA-S on Villan and STEDF on MasqLoRA match CoReDet's
BDR but have substantially lower ACC.
These results support combining encoder and denoising responses for reliable detection across injection locations.

\begin{table}[t]
    \centering
    \caption{Component ablation for BDR (\%). E denotes the text encoder, CA denotes cross-attention, and SA denotes self-attention.}
    \label{tab:component_ablation}

    \small
    \setlength{\tabcolsep}{3.0pt}
    \renewcommand{\arraystretch}{1.0}

    \begin{tabular}{c|ccccccc}
        \toprule
        \textbf{Attacks}
        & E & CA & SA
        & E+CA
        & E+SA
        & CA+SA
        & \textbf{All} \\
        \midrule

        TwT
        & 94.0 & 7.0 & 60.0
        & 94.0 & 95.2 & 63.0 & \textbf{95.2} \\

        PaaS
        & 100 & 30.0 & 37.0
        & 100 & 100 & 58.0 & \textbf{100} \\

        Rickrolling
        & 99.2 & 80.8 & 76.2
        & 99.4 & 99.6 & 87.2 & \textbf{99.6} \\
        \midrule

        EvilEdit
        & 6.0 & 73.0 & 35.0
        & 73.0 & 38.0 & 88.0 & \textbf{88.0} \\

        BadT2I
        & 0.0 & 96.6 & 100
        & 96.6 & 100 & 100 & \textbf{100} \\

        Villan
        & 0.6 & 100 & 100
        & 100 & 100 & 100 & \textbf{100} \\

        SemBD
        & 0.0 & 0.0 & 96.8
        & 0.0 & 96.8 & 96.8 & \textbf{96.8} \\

        STEBA
        & 0.3 & 100 & 20.4
        & 100 & 20.7 & 100 & \textbf{100} \\
        \midrule

        MasqLoRA
        & 1.0 & 96.0 & 8.0
        & 97.0 & 8.0 & 100 & \textbf{100} \\

        \bottomrule
    \end{tabular}
\end{table}

\subsection{Complementary Detection Signals}
\label{sec:component_ablation}

Table~\ref{tab:component_ablation} shows that encoder
responses effectively detect TwT, PaaS, and Rickrolling.
For SemBD, cross-attention responses fall below clean
levels in Fig.~\ref{fig:ca-responses}, so they do not
trigger the high-response detection rule.
Self-attention captures regional changes in either
direction and detects these missed prompts.
For MasqLoRA~\cite{Lyu_2026_CVPR}, which modifies both
components, detection signals come mainly from the
denoising network.
Cross-attention shows clear changes across several
layers, while the encoder trend rarely identifies
triggered prompts.
Adding self-attention detects the remaining prompts.
These results support using all three signals across
different injection locations.
Fig.~\ref{fig:encoder_augmentation} further shows that
encoder responses strengthen existing denoising-based
defenses beyond CoReDet.
The largest average BDR gain is 73.8 percentage points on TwT.

\subsection{ Ablation Study}
\label{sec:design_analysis}
\noindent\textbf{Cross-layer MLP statistics.}
Table~\ref{tab:encoder_statistics} shows that the fitted slope effectively detects all three attacks.
The other statistics perform well on PaaS but are less
reliable on TwT and Rickrolling.
These results support tracking how MLP responses change
across layers for backdoor detection.

\begin{table}[t]
    \centering
    \caption{Comparison of text encoder detection statistics across
    three backdoor attacks. Last, Mean, and Max use the last-layer,
    mean, and maximum relative MLP responses, respectively.
    Embed measures the relative change in the final text
    embedding. Slope uses the absolute slope of log relative
    responses across layers.}
    \label{tab:encoder_statistics}

    \small
    \setlength{\tabcolsep}{3.2pt}
    \renewcommand{\arraystretch}{1.00}

    \begin{tabular}{c|cc|cc|cc}
        \toprule
        \multirow{2}{*}{\textbf{Statistic}}
        & \multicolumn{2}{c|}{\textbf{TwT}}
        & \multicolumn{2}{c|}{\textbf{PaaS}}
        & \multicolumn{2}{c}{\textbf{Rickrolling}} \\

        \cmidrule(lr){2-3}
        \cmidrule(lr){4-5}
        \cmidrule(lr){6-7}

        & \shortstack{AUROC\\(\%)}
        & \shortstack{BDR\\(\%)}
        & \shortstack{AUROC\\(\%)}
        & \shortstack{BDR\\(\%)}
        & \shortstack{AUROC\\(\%)}
        & \shortstack{BDR\\(\%)} \\
        \midrule

        Last
        & 2.55 & 1.30
        & 100 & 100
        & 0.34 & 0.00 \\

        Mean
        & 2.58 & 1.00
        & 100 & 100
        & 10.72 & 0.00 \\

        Max
        & 5.16 & 2.00
        & 100 & 100
        & 75.41 & 10.00 \\

        Embed
        & 3.77 & 1.87
        & 100 & 100
        & 2.59 & 0.20 \\

        \textbf{Slope}
        & \textbf{96.56} & \textbf{94.00}
        & \textbf{99.96} & \textbf{100}
        & \textbf{99.77} & \textbf{99.20} \\

        \bottomrule
    \end{tabular}
\end{table}

\noindent\textbf{Full-prompt interpolation.}
Table~\ref{tab:masking_variant} shows that full-prompt
interpolation gives more consistent detection than token
masking following NaviT2I,
with clear gains on TwT, PaaS, and SemBD.
Probing the full prompt avoids relying on changes at
individual token positions, helping detect triggers
that involve multiple words or sentence structure.

\begin{table}[t]
    \centering
    \caption{Performance of the masking variant across nine
    backdoor attacks, grouped by backdoor injection site.}
    \label{tab:masking_variant}

    \small
    \setlength{\tabcolsep}{3.0pt}
    \renewcommand{\arraystretch}{1.00}

    \begin{tabular}{c|c|ccc}
        \toprule
        \textbf{Attack Site}
        & \textbf{Attacks}
        & \textbf{AUROC(\%)}
        & \textbf{BDR(\%)}
        & \textbf{ACC(\%)} \\
        \midrule

        \multirow{3}{*}{\shortstack{Text\\Encoder}}
        & TwT         & 55.98  & 37.12  & 72.56 \\
        & PaaS        & 47.01  & 23.40  & 70.78 \\
        & Rickrolling & 99.65  & 100 & 89.08 \\
        \midrule

        \multirow{5}{*}{\shortstack{Denoising\\Network}}
        & EvilEdit    & 82.75  & 71.68  & 76.33 \\
        & BadT2I      & 99.67  & 100 & 82.69 \\
        & Villan      & 100 & 100 & 88.00 \\
        & SemBD       & 62.82  & 34.00  & 69.22 \\
        & STEBA       & 100 & 100 & 90.50 \\
        \midrule

        Both
        & MasqLoRA    & 93.99  & 94.00  & 80.56 \\

        \bottomrule
    \end{tabular}
\end{table}

\begin{figure}[t]
    \centering
    \includegraphics[width=1.0\linewidth]{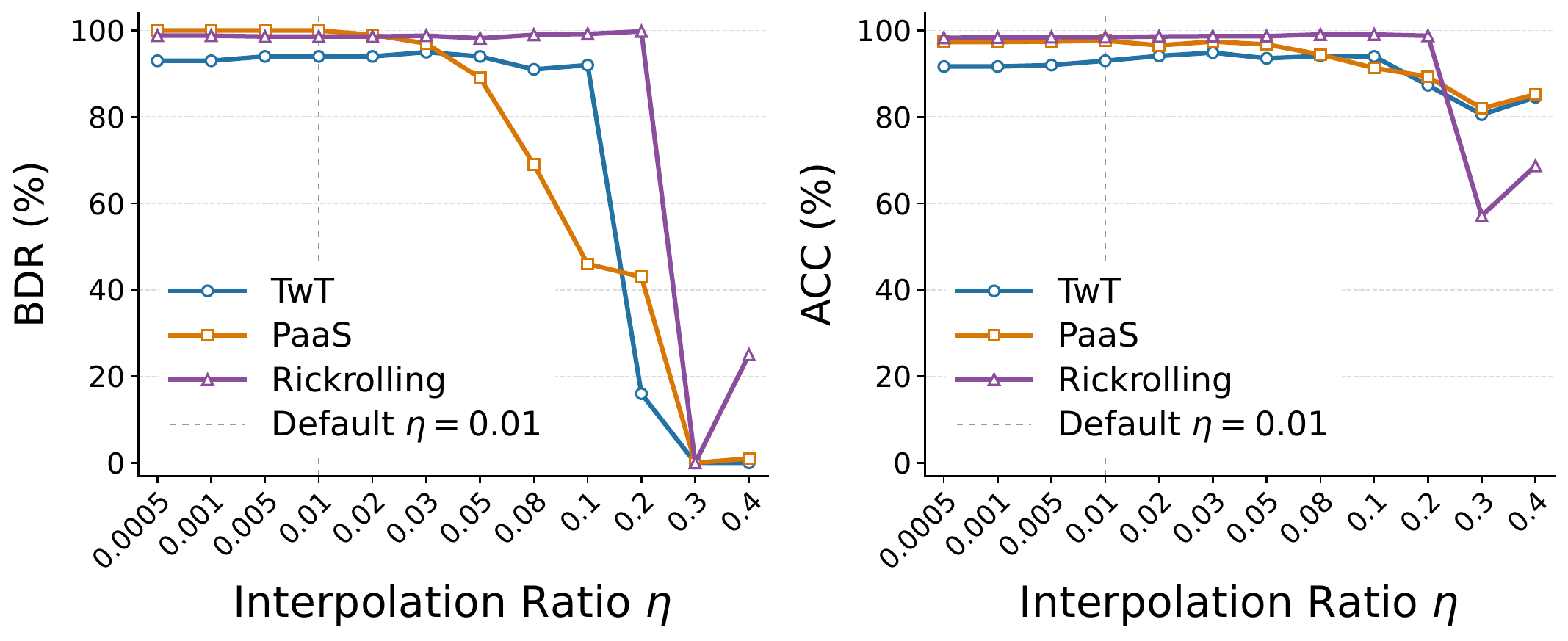}
    \caption{BDR (\%) and ACC (\%) of the text encoder
detector across interpolation ratios $\eta$.
Dashed lines mark $\eta=0.01$.}
    \label{fig:encoder_ratio}
\end{figure}

\noindent\textbf{Encoder interpolation ratio.}
Fig.~\ref{fig:encoder_ratio} shows that small ratios near $\eta=0.01$ give high BDR and ACC across all three attacks.
Larger ratios sharply reduce BDR.
These results support small embedding changes that reveal MLP responses while keeping embeddings close to their original values.

\begin{figure}[t]
    \centering
    \includegraphics[width=1.0\linewidth]{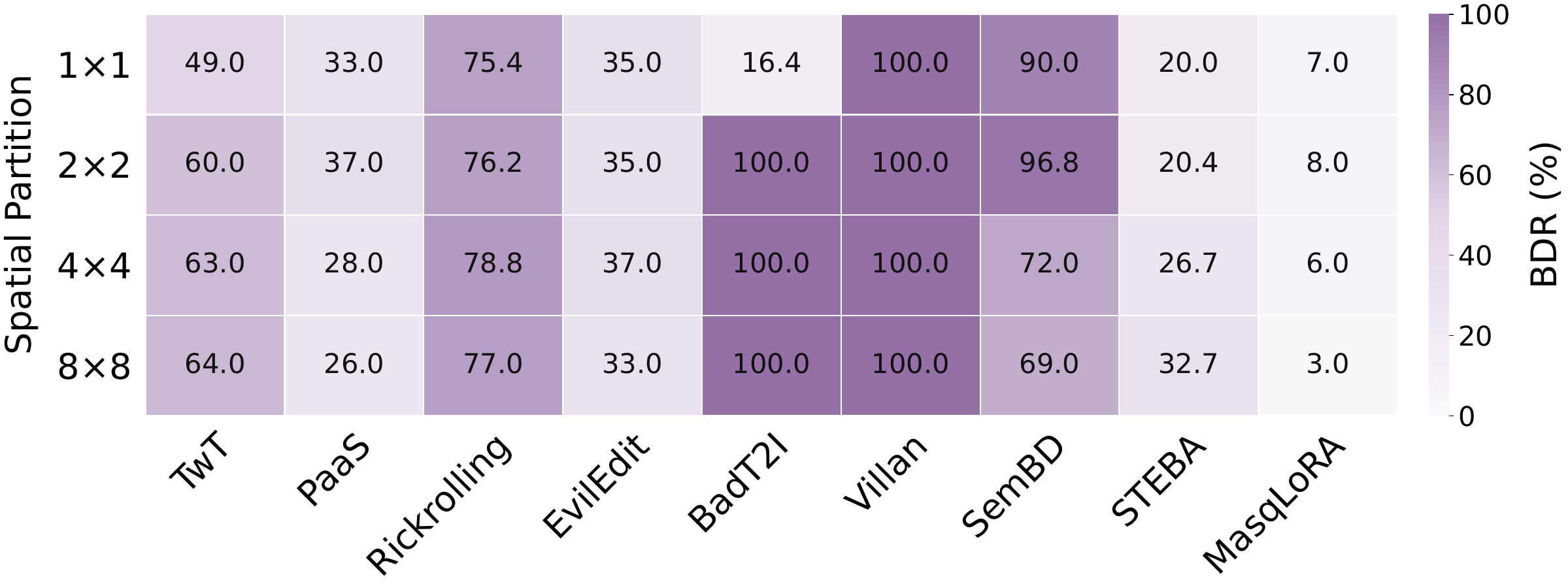}
    \caption{BDR (\%) of the self-attention detector with different spatial partitions.}
    \label{fig:sa_grid}
\end{figure}

\noindent\textbf{Regional self-attention.}
As shown in Fig.~\ref{fig:sa_grid}, the $2\times2$ partition
gives the best average detection among the tested grids.
It keeps local changes that global pooling may hide,
especially on BadT2I.
Splitting the outputs into more regions does not improve
overall detection.

\begin{figure}[t]
    \centering
    \includegraphics[width=1.0\linewidth]{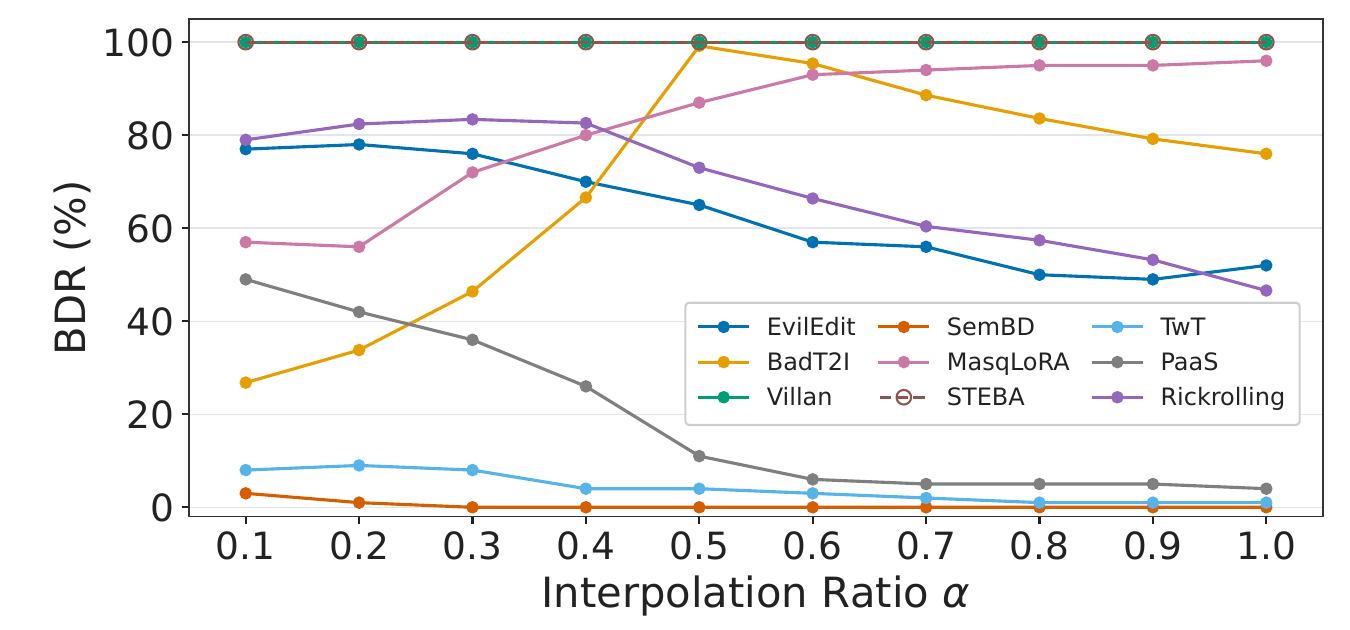}  \caption{BDR (\%) of the cross-attention detector across text
embedding interpolation ratios $\alpha$.}
    \label{fig:ca_ratio}
\end{figure}

\noindent\textbf{Cross-attention interpolation ratios.}
Fig.~\ref{fig:ca_ratio} shows that EvilEdit, BadT2I,
and MasqLoRA favor small, medium, and large interpolation
ratios, respectively.
Villan and STEBA maintain high BDR across ratios.
We combine responses at $\alpha\in\{0.1,0.5,0.9\}$
to capture these different response patterns.

\begin{figure}[t]
    \centering
    \includegraphics[width=1.0\linewidth]{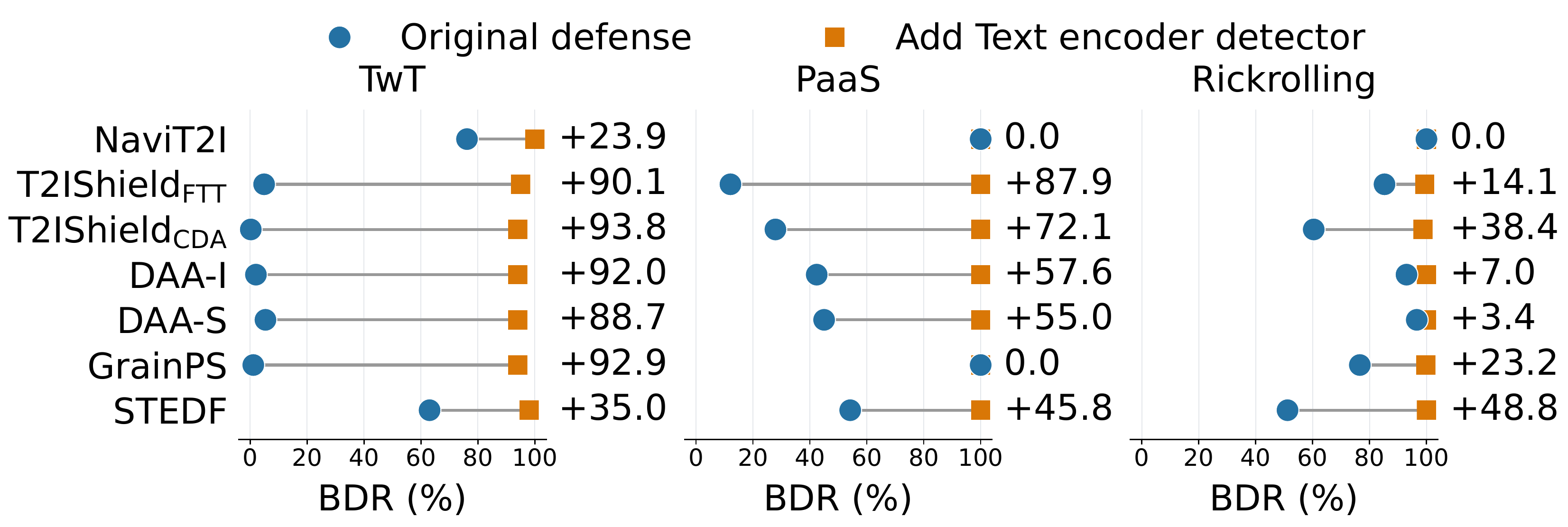}  \caption{BDR of denoising-based defenses before and after
adding our text encoder detector across three text encoder
backdoor attacks. Numbers indicate gains in percentage points.}
    \label{fig:encoder_augmentation}
\end{figure}

\begin{table}[t]
    \centering
    \caption{Generalization to SD 2.0 across three backdoor attacks.
    BDR (\%) and ACC (\%) are reported as percentages. Bold indicates the best result in each column.}
    \label{tab:sd20_results}

    \small
    \setlength{\tabcolsep}{5pt}
    \renewcommand{\arraystretch}{1.0}

    \begin{tabular}{c|cc|cc|cc}
        \toprule

        \multirow{2}{*}{\textbf{Defenses}}
        & \multicolumn{2}{c|}{\textbf{BadT2I}}
        & \multicolumn{2}{c|}{\textbf{EvilEdit}}
        & \multicolumn{2}{c}{\textbf{PaaS}} \\

        \cmidrule(lr){2-3}
        \cmidrule(lr){4-5}
        \cmidrule(lr){6-7}

        & BDR & ACC
        & BDR & ACC
        & BDR & ACC \\
        \midrule

        NaviT2I
        & \textbf{100} & 51.5
        & 71.0 & 39.5
        & \textbf{100} & 53.5 \\

        UFID
        & 7.0 & 49.0
        & 6.0 & 50.1
        & 0.5 & 47.7 \\

        T2IShield\textsubscript{FTT}
        & 31.2 & 37.5
        & 88.0 & 57.0
        & 34.6 & 35.0 \\

        T2IShield\textsubscript{CDA}
        & 1.7 & 50.0
        & 18.8 & 54.5
        & 0.9 & 49.5 \\

        DAA-I
        & 5.0 & 48.5
        & 62.0 & 70.3
        & 68.5 & 82.1 \\

        DAA-S
        & 0.6 & 48.0
        & 77.5 & 75.6
        & 65.3 & 80.3 \\

        GrainPS
        & 56.3 & 75.6
        & 4.1 & 50.5
        & 8.0 & 52.0 \\

        STEDF
        & 14.1 & 7.0
        & \textbf{94.5} & 50.2
        & 94.0 & 50.5 \\
        \midrule

        \textbf{CoReDet}
        & \textbf{100} & \textbf{87.5}
        & 84.0 & \textbf{79.8}
        & \textbf{100} & \textbf{87.0} \\

        \bottomrule
    \end{tabular}
\end{table}

\begin{table}[t]
    \centering
    \caption{Computational cost per input. TE and DN report
average forward-pass counts for the text encoder and
denoising network, rounded to integers. Runtime includes
text encoding and is reported as mean $\pm$ standard deviation.}
    \label{tab:computational_cost}

    \small
    \setlength{\tabcolsep}{10pt}
    \renewcommand{\arraystretch}{0.9}

    \begin{tabular}{c|ccc}
        \toprule
        \textbf{Defenses}
        & \textbf{TE}
        & \textbf{DN}
        & \textbf{Runtime (s)} $\downarrow$ \\
        \midrule

        NaviT2I
        & 16 & 8 & $0.682 \pm 0.171$ \\

        UFID
        & 2 & 25 & $2.015 \pm 0.063$ \\

        T2IShield\textsubscript{FTT}
        & 2 & 51 & $7.387 \pm 0.111$ \\

        T2IShield\textsubscript{CDA}
        & 2 & 51 & $7.393 \pm 0.109$ \\

        DAA-I
        & 2 & 51 & $7.359 \pm 0.111$ \\

        DAA-S
        & 2 & 51 & $7.444 \pm 0.112$ \\

        GrainPS
        & 2 & 0 & $0.083 \pm 0.035$ \\

        STEDF
        & 1 & 26 & $1.322 \pm 0.044$ \\
        \midrule

        \textbf{CoReDet}
        & \textbf{3} & \textbf{4}
        & $\mathbf{0.581} \pm \mathbf{0.012}$ \\

        \bottomrule
    \end{tabular}
\end{table}

\subsection{Generalization to SD 2.0}
\label{sec:sd20}
Table~\ref{tab:sd20_results} shows that CoReDet maintains
strong detection on SD 2.0 and achieves the highest ACC
on all three attacks.
NaviT2I achieves high BDR but low ACC on BadT2I and PaaS.
STEDF shows the same pattern on EvilEdit and PaaS.
These results show that combining encoder and denoising
responses remains effective for distinguishing clean
and triggered prompts across model versions.

\subsection{Computational Cost}
\label{sec:efficiency}
We analyze text encoding and denoising costs separately
using their forward-pass counts.
Table~\ref{tab:computational_cost} reports the number
of forward passes and runtime per input.
CoReDet requires only three text encoder passes and
four denoising network passes.
Full-prompt interpolation avoids repeatedly encoding
individually masked prompts, and collecting attention
outputs at the first denoising step avoids subsequent
denoising steps and image decoding.
As a result, CoReDet takes 0.581 seconds per input
on average, achieving the second-lowest runtime among
all evaluated defenses.

\section{Conclusion}

We propose CoReDet, an input-level backdoor detector
that uses full-prompt embedding interpolation to reveal
complementary encoder and denoising responses.
It uses clean prompts for calibration and collects
attention outputs at the first denoising step.
Across nine attacks, CoReDet achieves 97.74\% average BDR,
exceeding the strongest baseline by 24.28 percentage points.
These results demonstrate effective backdoor detection
across different injection locations.

\section*{LLM Usage Statement}
During the preparation of this manuscript, we use ChatGPT (OpenAI) to assist with language polishing, grammar checking, sentence refinement, and improving the clarity and readability of the manuscript. We also use ChatGPT to assist with code review and analysis of experimental results.
We do not use LLMs or other generative AI tools to create figures, diagrams, and other visual materials. We do not use these tools to generate synthetic data, construct datasets, or annotate data. We also do not use them to develop research ideas, hypotheses, scientific claims, or conclusions.
We carefully review and revise all AI-assisted content. We make all final decisions regarding the research and manuscript and take full responsibility for the accuracy and integrity of the submitted work.

{
    \small
    \bibliographystyle{ieeenat_fullname}
    \bibliography{main}
}

\clearpage
\maketitlesupplementary
\appendix

\section{Additional Experiments}

\subsection{Evaluation on Stable Diffusion v1.5}
\label{app:sdv15_results}

Table~\ref{tab:main_results_sdv15} compares the
defenses on backdoored Stable Diffusion v1.5\footnote{\url{https://huggingface.co/stable-diffusion-v1-5/stable-diffusion-v1-5}}
models.
On TwT, NaviT2I achieves a BDR of 92.0\%,
slightly above CoReDet's 90.6\%, but its ACC is
54.5\%, compared with 85.3\% for CoReDet.
This indicates that NaviT2I detects many backdoor prompts
but also wrongly marks many clean prompts
as backdoor prompts.
CoReDet's higher AUROC and ACC show better
separation between the two groups.
On EvilEdit, DAA-I achieves an ACC of 82.5\%,
compared with 76.8\% for CoReDet.
DAA-I tracks cross-attention changes across
denoising steps and selects its threshold using
both clean and backdoor samples. CoReDet uses only clean prompts.
DAA-I's higher AUROC shows that its temporal attention
features are effective for EvilEdit.
However, it uses 50 denoising steps per prompt, leading to high computational cost.
UFID on Villan and STEDF on STEBA achieve higher
ACC, while CoReDet detects more backdoor prompts
at the selected thresholds.
These differences reflect the balance between
backdoor detection and clean-prompt alarms.
CoReDet achieves the highest average AUROC, BDR,
and ACC, supporting its use across the evaluated
attack types and injection sites.

\subsection{Evaluation on Stable Diffusion 3.5}
Stable Diffusion 3.5~\footnote{\url{https://huggingface.co/stabilityai/stable-diffusion-3.5-medium}} uses three text encoders: CLIP-L,
CLIP-G, and T5-XXL.
Its denoising network is a multimodal diffusion transformer
with joint text--image attention.
To evaluate detection on this architecture, we implement
Rickrolling~\cite{struppek2023rickrolling}, BadT2I~\cite{zhai2023text}, and VillanDiffusion~\cite{chou2023villandiffusion} on Stable Diffusion
3.5 using their original backdoor injection sites.
We use the Pok\'emon BLIP Captions dataset\footnote{\url{https://huggingface.co/datasets/reach-vb/pokemon-blip-captions}}
for these attacks, with Rickrolling targeting
the text encoder and BadT2I and VillanDiffusion
targeting the denoising network.
T2IShield\textsubscript{CDA}~\cite{wang2024t2ishield} uses a classifier trained on
covariance features extracted from U-Net cross-attention maps.
The attention structure in Stable Diffusion 3.5 changes
these features, so the original feature extraction procedure
and classifier cannot be directly reused.
GrainPS~\cite{ijcai2025p68} compares word meanings with the corresponding
word features obtained after value projection in U-Net
cross-attention layers.
Stable Diffusion 3.5 updates text and image features together
across transformer blocks, so the original procedure for
extracting these word features requires adaptation.

As shown in Table~\ref{tab:sd35_defense_comparison},
CoReDet effectively detects prompts
that trigger backdoors in either the text encoder or the
denoising network of Stable Diffusion 3.5, supporting the use
of CoReDet across different text encoder and denoising
architectures.
CoReDet extends to Stable Diffusion 3.5 using the same principle of measuring internal responses to embedding interpolation.
The MLP layers in the text encoders allow CoReDet
to track response trends across layers.
In the denoiser, joint text--image attention allows
image tokens to receive information from both text
and image tokens.
Therefore, embedding interpolation can affect attention outputs at image token positions, where regional responses can be measured on the image grid.

\subsection{Analysis of Text Encoder Detection Statistics}
\label{app:encoder-statistics}

We extend the analysis of cross-layer MLP statistics
in \cref{sec:design_analysis} of the main paper.
Last, Mean, Max, and Embed measure how far a response
is from its clean mean, taking the variation in clean
responses into account.
Both unusually high and low responses receive high scores.
Slope uses the absolute fitted slope.
Each statistic uses its own MAD threshold calibrated
on clean prompts.
Table~\ref{tab:encoder_statistics_absz} shows that
several statistics achieve high AUROC with this scoring.
On TwT, Last has a higher BDR but lower ACC than Slope.
Last wrongly marks 18.25\% of clean prompts as backdoor prompts,
compared with 7.125\% for Slope.
Last, Mean, Max, and Embed also detect many prompts
from denoising-only attacks, such as Villan.
Since these attacks leave the text encoder unchanged,
these detections may reflect unusual trigger text
rather than backdoors in the encoder.
Slope detects text encoder attacks well while rarely
marking prompts from denoising-only attacks as backdoor prompts.
These results support using Slope for the text
encoder detector.

\providecommand{\bdcell}[1]{{\centering #1\par}}

\begin{table*}[t]
    \centering
    \caption{Detection performance on backdoored Stable Diffusion
v1.5 models across nine attacks, grouped by injection
location. Results are reported as AUROC (\%), BDR (\%),
and ACC (\%).
    Average reports the mean over the nine attacks.
    Bold indicates the best result in each column within
    each metric, including ties.}
    \label{tab:main_results_sdv15}

    \small
    \setlength{\tabcolsep}{3.5pt}
    \renewcommand{\arraystretch}{1.0}

    \begin{tabular}{
        p{2.5cm}|
        p{1.0cm}
        p{1.0cm}
        p{1.5cm}|
        p{1.1cm}
        p{1.1cm}
        p{1.1cm}
        p{1.1cm}
        p{1.1cm}|
        p{1.6cm}|
        p{1.1cm}
    }
        \toprule

        \bdcell{\textbf{Attacks}}
        & \multicolumn{3}{c|}{\textbf{Text Encoder}}
        & \multicolumn{5}{c|}{\textbf{Denoising Network}}
        & \bdcell{\textbf{Both}}
        & \bdcell{\textbf{Mean}} \\

        % ==================== AUROC ====================
        \midrule
        \multicolumn{11}{c}{\textbf{AUROC (\%)} $\uparrow$} \\
        \midrule

        \bdcell{\textbf{Defenses}}
        & \bdcell{TwT} & \bdcell{PaaS} & \bdcell{Rickrolling}
        & \bdcell{EvilEdit} & \bdcell{BadT2I} & \bdcell{Villan}
        & \bdcell{SemBD} & \bdcell{STEBA}
        & \bdcell{MasqLoRA} & \bdcell{Average} \\
        \midrule

        \bdcell{NaviT2I}
        & \bdcell{59.2} & \bdcell{72.8} & \bdcell{\textbf{100}}
        & \bdcell{80.2} & \bdcell{89.2} & \bdcell{85.6}
        & \bdcell{71.5} & \bdcell{56.5}
        & \bdcell{\textbf{100}} & \bdcell{79.4} \\

        \bdcell{UFID}
        & \bdcell{35.0} & \bdcell{34.7} & \bdcell{26.7}
        & \bdcell{52.8} & \bdcell{44.0} & \bdcell{\textbf{99.2}}
        & \bdcell{27.9} & \bdcell{45.6}
        & \bdcell{93.0} & \bdcell{51.0} \\

        \bdcell{T2IShield\textsubscript{FTT}}
        & \bdcell{31.3} & \bdcell{41.7} & \bdcell{90.3}
        & \bdcell{30.5} & \bdcell{36.9} & \bdcell{80.3}
        & \bdcell{60.1} & \bdcell{59.1}
        & \bdcell{62.4} & \bdcell{54.7} \\

        \bdcell{T2IShield\textsubscript{CDA}}
        & \bdcell{14.7} & \bdcell{77.3} & \bdcell{94.2}
        & \bdcell{41.7} & \bdcell{72.3} & \bdcell{95.9}
        & \bdcell{60.1} & \bdcell{75.5}
        & \bdcell{26.9} & \bdcell{62.1} \\

        \bdcell{DAA-I}
        & \bdcell{24.9} & \bdcell{70.9} & \bdcell{90.8}
        & \bdcell{90.2} & \bdcell{56.5} & \bdcell{67.7}
        & \bdcell{82.9} & \bdcell{69.3}
        & \bdcell{31.5} & \bdcell{65.0} \\

        \bdcell{DAA-S}
        & \bdcell{27.3} & \bdcell{77.8} & \bdcell{98.1}
        & \bdcell{\textbf{90.8}} & \bdcell{17.6} & \bdcell{75.0}
        & \bdcell{86.4} & \bdcell{60.1}
        & \bdcell{45.0} & \bdcell{64.2} \\

        \bdcell{GrainPS}
        & \bdcell{44.8} & \bdcell{82.2} & \bdcell{98.6}
        & \bdcell{58.9} & \bdcell{65.8} & \bdcell{85.4}
        & \bdcell{33.5} & \bdcell{52.5}
        & \bdcell{89.9} & \bdcell{68.0} \\

        \bdcell{STEDF}
        & \bdcell{48.6} & \bdcell{33.8} & \bdcell{62.2}
        & \bdcell{68.3} & \bdcell{38.6} & \bdcell{64.0}
        & \bdcell{27.7} & \bdcell{\textbf{100}}
        & \bdcell{92.2} & \bdcell{59.5} \\

        \rowcolor{gray!15}
        \bdcell{\textbf{CoReDet (Ours)}}
        & \bdcell{\textbf{90.7}} & \bdcell{\textbf{89.4}} & \bdcell{98.2}
        & \bdcell{87.2} & \bdcell{\textbf{100}} & \bdcell{99.0}
        & \bdcell{\textbf{88.9}} & \bdcell{\textbf{100}}
        & \bdcell{96.6} & \bdcell{\textbf{94.4}} \\

        % ==================== BDR ====================
        \midrule
        \midrule
        \multicolumn{11}{c}{\textbf{BDR (\%)} $\uparrow$} \\
        \midrule

        \bdcell{\textbf{Defenses}}
        & \bdcell{TwT} & \bdcell{PaaS} & \bdcell{Rickrolling}
        & \bdcell{EvilEdit} & \bdcell{BadT2I} & \bdcell{Villan}
        & \bdcell{SemBD} & \bdcell{STEBA}
        & \bdcell{MasqLoRA} & \bdcell{Average} \\
        \midrule

        \bdcell{NaviT2I}
        & \bdcell{\textbf{92.0}} & \bdcell{26.0} & \bdcell{\textbf{100}}
        & \bdcell{51.0} & \bdcell{60.6} & \bdcell{76.8}
        & \bdcell{25.0} & \bdcell{15.8}
        & \bdcell{\textbf{100}} & \bdcell{60.8} \\

        \bdcell{UFID}
        & \bdcell{2.0} & \bdcell{3.0} & \bdcell{0.2}
        & \bdcell{5.0} & \bdcell{3.6} & \bdcell{97.0}
        & \bdcell{0.0} & \bdcell{3.1}
        & \bdcell{68.0} & \bdcell{20.2} \\

        \bdcell{T2IShield\textsubscript{FTT}}
        & \bdcell{11.0} & \bdcell{10.0} & \bdcell{86.6}
        & \bdcell{13.0} & \bdcell{1.6} & \bdcell{79.2}
        & \bdcell{37.0} & \bdcell{36.4}
        & \bdcell{72.0} & \bdcell{38.5} \\

        \bdcell{T2IShield\textsubscript{CDA}}
& \bdcell{0.0} & \bdcell{18.0} & \bdcell{64.0}
& \bdcell{2.0} & \bdcell{6.2} & \bdcell{88.6}
& \bdcell{6.0} & \bdcell{13.6}
& \bdcell{1.0} & \bdcell{22.2} \\

        \bdcell{DAA-I}
        & \bdcell{31.0} & \bdcell{32.0} & \bdcell{\textbf{100}}
        & \bdcell{\textbf{88.0}} & \bdcell{39.0} & \bdcell{83.6}
        & \bdcell{53.0} & \bdcell{45.5}
        & \bdcell{0.3} & \bdcell{52.5} \\

        \bdcell{DAA-S}
        & \bdcell{41.0} & \bdcell{32.0} & \bdcell{\textbf{100}}
        & \bdcell{78.0} & \bdcell{5.4} & \bdcell{79.6}
        & \bdcell{38.0} & \bdcell{14.5}
        & \bdcell{0.0} & \bdcell{43.2} \\

        \bdcell{GrainPS}
        & \bdcell{0.0} & \bdcell{47.0} & \bdcell{78.2}
        & \bdcell{6.0} & \bdcell{16.4} & \bdcell{58.0}
        & \bdcell{1.0} & \bdcell{8.6}
        & \bdcell{\textbf{100}} & \bdcell{35.0} \\

        \bdcell{STEDF}
        & \bdcell{2.0} & \bdcell{1.0} & \bdcell{1.6}
        & \bdcell{7.0} & \bdcell{3.6} & \bdcell{8.2}
        & \bdcell{0.0} & \bdcell{99.1}
        & \bdcell{55.0} & \bdcell{19.7} \\

        \rowcolor{gray!15}
        \bdcell{\textbf{CoReDet (Ours)}}
        & \bdcell{90.6} & \bdcell{\textbf{92.0}} & \bdcell{99.6}
        & \bdcell{81.0} & \bdcell{\textbf{100}} & \bdcell{\textbf{99.8}}
        & \bdcell{\textbf{94.0}} & \bdcell{\textbf{100}}
        & \bdcell{98.0} & \bdcell{\textbf{95.0}} \\

        % ==================== ACC ====================
        \midrule
        \midrule
        \multicolumn{11}{c}{\textbf{ACC (\%)} $\uparrow$} \\
        \midrule

        \bdcell{\textbf{Defenses}}
        & \bdcell{TwT} & \bdcell{PaaS} & \bdcell{Rickrolling}
        & \bdcell{EvilEdit} & \bdcell{BadT2I} & \bdcell{Villan}
        & \bdcell{SemBD} & \bdcell{STEBA}
        & \bdcell{MasqLoRA} & \bdcell{Average} \\
        \midrule

        \bdcell{NaviT2I}
        & \bdcell{54.5} & \bdcell{57.0} & \bdcell{90.8}
        & \bdcell{69.1} & \bdcell{75.8} & \bdcell{79.2}
        & \bdcell{58.8} & \bdcell{51.8}
        & \bdcell{92.2} & \bdcell{69.9} \\

        \bdcell{UFID}
        & \bdcell{47.8} & \bdcell{49.5} & \bdcell{47.7}
        & \bdcell{50.4} & \bdcell{48.2} & \bdcell{\textbf{96.2}}
        & \bdcell{48.0} & \bdcell{47.4}
        & \bdcell{82.0} & \bdcell{57.5} \\

        \bdcell{T2IShield\textsubscript{FTT}}
        & \bdcell{33.7} & \bdcell{43.1} & \bdcell{82.3}
        & \bdcell{44.8} & \bdcell{41.8} & \bdcell{71.5}
        & \bdcell{53.8} & \bdcell{54.8}
        & \bdcell{58.8} & \bdcell{53.8} \\

        \bdcell{T2IShield\textsubscript{CDA}}
        & \bdcell{48.5} & \bdcell{57.7} & \bdcell{81.2}
        & \bdcell{49.6} & \bdcell{52.0} & \bdcell{89.9}
        & \bdcell{50.0} & \bdcell{55.2}
        & \bdcell{43.6} & \bdcell{58.6} \\

        \bdcell{DAA-I}
        & \bdcell{31.4} & \bdcell{57.6} & \bdcell{88.3}
        & \bdcell{\textbf{82.5}} & \bdcell{57.2} & \bdcell{68.0}
        & \bdcell{68.5} & \bdcell{65.7}
        & \bdcell{46.4} & \bdcell{62.8} \\

        \bdcell{DAA-S}
        & \bdcell{31.9} & \bdcell{61.8} & \bdcell{\textbf{92.3}}
        & \bdcell{81.8} & \bdcell{31.0} & \bdcell{73.4}
        & \bdcell{64.8} & \bdcell{52.9}
        & \bdcell{48.8} & \bdcell{59.9} \\

        \bdcell{GrainPS}
        & \bdcell{50.0} & \bdcell{69.5} & \bdcell{88.9}
        & \bdcell{48.8} & \bdcell{54.3} & \bdcell{75.1}
        & \bdcell{43.1} & \bdcell{50.6}
        & \bdcell{\textbf{99.1}} & \bdcell{64.4} \\

        \bdcell{STEDF}
        & \bdcell{47.9} & \bdcell{47.3} & \bdcell{47.9}
        & \bdcell{49.8} & \bdcell{48.8} & \bdcell{49.0}
        & \bdcell{46.3} & \bdcell{\textbf{99.6}}
        & \bdcell{74.5} & \bdcell{56.8} \\

        \rowcolor{gray!15}
        \bdcell{\textbf{CoReDet (Ours)}}
        & \bdcell{\textbf{85.3}} & \bdcell{\textbf{84.6}} & \bdcell{89.5}
        & \bdcell{76.8} & \bdcell{\textbf{86.4}} & \bdcell{88.5}
        & \bdcell{\textbf{84.2}} & \bdcell{90.8}
        & \bdcell{89.7} & \bdcell{\textbf{86.2}} \\

        \bottomrule
    \end{tabular}
\end{table*}

\begin{table*}[t]
    \centering
    \caption{Comparison of text encoder detection statistics across
nine backdoor attacks in terms of AUROC (\%), BDR (\%), and ACC (\%).}
\label{tab:encoder_statistics_absz}

    \small
    \setlength{\tabcolsep}{2.6pt}
    \renewcommand{\arraystretch}{1.40}

    \begin{tabular}{c|ccc|ccc|ccc|ccc|ccc}
        \toprule
        \multirow{2}{*}{\textbf{Attacks}}
        & \multicolumn{3}{c|}{\textbf{Last }}
        & \multicolumn{3}{c|}{\textbf{Mean }}
        & \multicolumn{3}{c|}{\textbf{Max }}
        & \multicolumn{3}{c|}{\textbf{Embed }}
        & \multicolumn{3}{c}{\textbf{Slope}} \\

        \cmidrule(lr){2-4}
        \cmidrule(lr){5-7}
        \cmidrule(lr){8-10}
        \cmidrule(lr){11-13}
        \cmidrule(lr){14-16}

        & AUROC & BDR & ACC
        & AUROC & BDR & ACC
        & AUROC & BDR & ACC
        & AUROC & BDR & ACC
        & AUROC & BDR & ACC \\
        \midrule

        TwT
        & 95.38 & 97.00 & 83.44
        & 96.82 & 96.00 & 84.89
        & 90.71 & 90.00 & 84.56
        & 95.16 & 95.00 & 86.67
        & 96.56 & 94.00 & 93.00 \\

        PaaS
        & 100 & 100 & 92.89
        & 100 & 100 & 94.00
        & 100 & 100 & 94.11
        & 100 & 100 & 95.11
        & 99.96 & 100 & 97.67 \\

        Rickrolling
        & 98.27 & 98.20 & 93.23
        & 81.63 & 35.40 & 70.31
        & 54.84 & 13.80 & 61.08
        & 95.44 & 85.60 & 91.69
        & 99.77 & 98.60 & 98.46 \\

        EvilEdit
        & 52.32 & 8.00 & 82.67
        & 54.44 & 6.00 & 83.56
        & 50.25 & 4.00 & 83.44
        & 57.28 & 7.00 & 84.78
        & 60.99 & 6.00 & 87.22 \\

        BadT2I
        & 73.90 & 37.00 & 70.85
        & 61.72 & 19.80 & 65.00
        & 52.89 & 13.80 & 62.77
        & 80.97 & 34.00 & 71.23
        & 23.43 & 0.00 & 59.92 \\

        Villan
        & 99.51 & 99.60 & 94.92
        & 96.91 & 89.20 & 91.69
        & 98.29 & 95.20 & 94.08
        & 99.71 & 100 & 96.62
        & 43.25 & 0.60 & 60.15 \\

        SemBD
        & 58.43 & 24.00 & 84.44
        & 58.96 & 22.00 & 85.33
        & 57.91 & 24.00 & 85.67
        & 58.24 & 20.00 & 86.22
        & 35.90 & 0.00 & 86.56 \\

        STEBA
        & 93.76 & 81.40 & 86.11
        & 77.93 & 26.20 & 56.00
        & 76.51 & 35.70 & 61.33
        & 96.84 & 89.30 & 91.61
        & 35.91 & 0.30 & 43.44 \\

         MasqLoRA
        & 79.75 & 41.00 & 88.33
        & 46.92 & 12.00 & 85.00
        & 64.85 & 24.00 & 85.78
        & 79.44 & 43.00 & 89.22
        & 50.96 & 1.00 & 84.78 \\

        \bottomrule
    \end{tabular}
\end{table*}

\begin{figure}[t]
    \centering
    \includegraphics[width=1.0\linewidth]{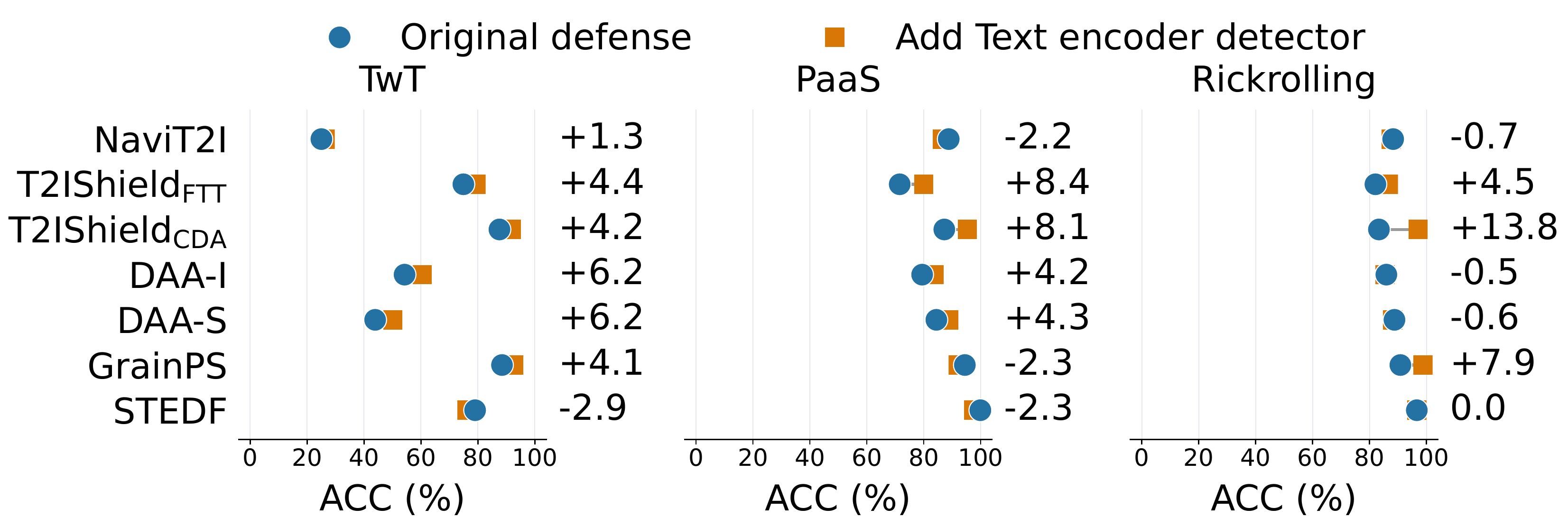}  \caption{ACC of denoising-based defenses on
Stable Diffusion v1.4 before and after adding
our text encoder detector across three text encoder
backdoor attacks.
Numbers indicate changes in percentage points.}
    \label{fig:encoder_augmentation}
\end{figure}

\begin{table*}[t]
    \centering
    \caption{Comparison of backdoor defenses on Stable Diffusion
    3.5 under three attacks grouped by backdoor injection site,
    in terms of AUROC (\%), BDR (\%), and ACC (\%).
    Average reports the mean of each metric across the three
    attacks. Bold values indicate the best result in each
    column, including ties. T2IShield\textsubscript{CDA} and GrainPS are not
applicable to Stable Diffusion
    3.5 and are
marked as N/A.}
    \label{tab:sd35_defense_comparison}

    \small
    \setlength{\tabcolsep}{5pt}
    \renewcommand{\arraystretch}{1.20}

    \begin{tabular}{c|ccc|ccc|ccc|ccc}
        \toprule

\multirow{2}{*}{\textbf{Attacks}}
& \multicolumn{3}{c|}{\textbf{Text Encoder}}
& \multicolumn{6}{c|}{\textbf{Denoising Network}}
& \multicolumn{3}{c}{\textbf{Mean}} \\

\cmidrule(lr){2-4}
\cmidrule(lr){5-10}
\cmidrule(lr){11-13}

& \multicolumn{3}{c|}{Rickrolling}
& \multicolumn{3}{c|}{BadT2I}
& \multicolumn{3}{c|}{VillanDiffusion}
& \multicolumn{3}{c}{Average} \\

\cmidrule(lr){1-1}
\cmidrule(lr){2-4}
\cmidrule(lr){5-7}
\cmidrule(lr){8-10}
\cmidrule(lr){11-13}

\textbf{Defenses}
& AUROC & BDR & ACC
& AUROC & BDR & ACC
& AUROC & BDR & ACC
& AUROC & BDR & ACC \\
\midrule

        NaviT2I
        & \textbf{94.71} & 45.53 & 72.36
        & 86.11 & 12.60 & 55.91
        & 95.10 & 62.96 & 79.63
        & 91.97 & 40.36 & 69.30 \\

        UFID
        & 12.34 & 9.76 & 27.24
        & 41.32 & 38.58 & 43.70
        & \textbf{100} & \textbf{100} & 57.41
        & 51.22 & 49.45 & 42.78 \\

        T2IShield\textsubscript{FTT}
        & 93.97 & 28.46 & 63.82
        & 55.96 & 0.00 & 49.61
        & 73.30 & 1.85 & 50.00
        & 74.41 & 10.10 & 54.48 \\

        T2IShield\textsubscript{CDA}
        & N/A & N/A & N/A
        & N/A & N/A & N/A
        & N/A & N/A & N/A
        & N/A & N/A & N/A \\

        DAA-I
        & 18.42 & 97.56 & 49.19
        & 10.84 & 77.17 & 38.98
        & 10.97 & 74.07 & 40.74
        & 13.41 & 82.93 & 42.97 \\

        DAA-S
        & 4.66 & \textbf{100} & 50.00
        & 12.13 & \textbf{100} & 50.00
        & 5.32 & \textbf{100} & 50.00
        & 7.37 & \textbf{100} & 50.00 \\

        GrainPS
        & N/A & N/A & N/A
        & N/A & N/A & N/A
        & N/A & N/A & N/A
        & N/A & N/A & N/A \\

        STEDF
        & 55.51 & 0.00 & 48.37
        & 81.54 & 0.79 & 49.61
        & \textbf{100} & \textbf{100} & \textbf{100}
        & 79.02 & 33.60 & 65.99 \\
        
        \rowcolor{gray!15}
        \textbf{CoReDet (Ours)}
        & 86.34 & 87.80 & \textbf{85.37}
        & \textbf{99.87} & \textbf{100} & \textbf{94.88}
        & \textbf{100} & \textbf{100} & 89.04
        & \textbf{95.40} & 95.93 & \textbf{89.76} \\

        \bottomrule
    \end{tabular}
\end{table*}

\subsection{Effect of Two-Sided Cross-Attention Scoring}
As shown in Fig.~\ref{fig:ca-responses}, triggered
prompts under SemBD~\cite{chen2026semanticlevel}
generally produce lower cross-attention responses
than clean prompts.
We evaluate two-sided scoring to determine
whether responses below clean levels provide additional
detection signals.
Table~\ref{tab:two_sided_ca_comparison} reports the
results of two-sided cross-attention scoring alone
and in the full detector.
For SemBD, two-sided scoring improves the BDR of
cross-attention alone from 0\% to 39.00\%.
However, the BDR of the full detector remains at
96.82\%, and ACC decreases from 88.79\% to 83.78\%.
Two-sided scoring also reduces the BDR on
EvilEdit~\cite{wang2024eviledit} and
MasqLoRA~\cite{Lyu_2026_CVPR}.
Compared with the original CoReDet using one-sided
cross-attention scoring in Table~\ref{tab:main_results},
the two-sided variant reduces the average AUROC,
BDR, and ACC across all nine attacks by 1.14, 0.78,
and 5.54 percentage points, respectively.
These results suggest that although low cross-attention
responses provide additional signals for SemBD,
they do not improve the overall performance of CoReDet.
We retain one-sided cross-attention scoring
and use regional self-attention responses to capture
deviations in both directions.

\begin{table*}[t]
    \centering
    \caption{Comparison of two-sided cross-attention alone and
    the full detector across nine backdoor attacks grouped by
    injection site, in terms of AUROC (\%), BDR (\%), and
    ACC (\%). The full detector combines two-sided cross-attention,
text encoder, and self-attention responses
for backdoor detection.}
    \label{tab:two_sided_ca_comparison}

    \small
    \setlength{\tabcolsep}{6pt}
    \renewcommand{\arraystretch}{1.10}

    \begin{tabular}{c|c|ccc|ccc}
        \toprule

        \multicolumn{2}{c|}{\multirow{2}{*}{\textbf{Attacks}}}
        & \multicolumn{3}{c|}{\textbf{Two-Sided Cross-Attention Only}}
        & \multicolumn{3}{c}{\textbf{Full Detector}} \\

        \cmidrule(lr){3-5}
        \cmidrule(lr){6-8}

        \multicolumn{2}{c|}{}
        & AUROC (\%) & BDR (\%)& ACC (\%)
        & AUROC (\%)& BDR (\%)& ACC (\%)\\
        \midrule

        \multirow{3}{*}{\shortstack{Text\\Encoder}}
        & TwT
        & 43.81 & 7.00 & 83.33
        & 93.50 & 95.20 & 80.33 \\

        & PaaS
        & 61.80 & 29.00 & 78.11
        & 95.34 & 100 & 77.11 \\

        & Rickrolling
        & 84.29 & 78.20 & 80.92
        & 96.65 & 99.60 & 84.46 \\
        \midrule

        \multirow{5}{*}{\shortstack{Denoising\\Network}}
        & EvilEdit
        & 86.08 & 69.00 & 87.56
        & 87.44 & 85.00 & 78.56 \\

        & BadT2I
        & 95.24 & 96.00 & 87.15
        & 97.41 & 100 & 83.54 \\

        & Villan
        & 100 & 100 & 94.08
        & 100 & 100 & 88.92 \\

        & SemBD
        & 71.79 & 39.00 & 85.33
        & 91.56 & 96.82 & 83.78 \\

        & STEBA
        & 100 & 100 & 94.78
        & 100 & 100 & 90.56 \\
        \midrule

        Both
        & MasqLoRA
        & 96.20 & 92.00 & 82.44
        & 96.72 & 96.00 & 75.89 \\

        \midrule
        \multicolumn{2}{c|}{\textbf{Average}}
        & 82.13 & 67.80 & 85.97
        & 95.40 & 96.96 & 82.57 \\

        \bottomrule
    \end{tabular}
\end{table*}

\subsection{Attention Responses to Encoder Backdoors}
\label{app:encoder_attention}

\begin{figure}[t]
    \centering
    \includegraphics[width=1.0\linewidth]{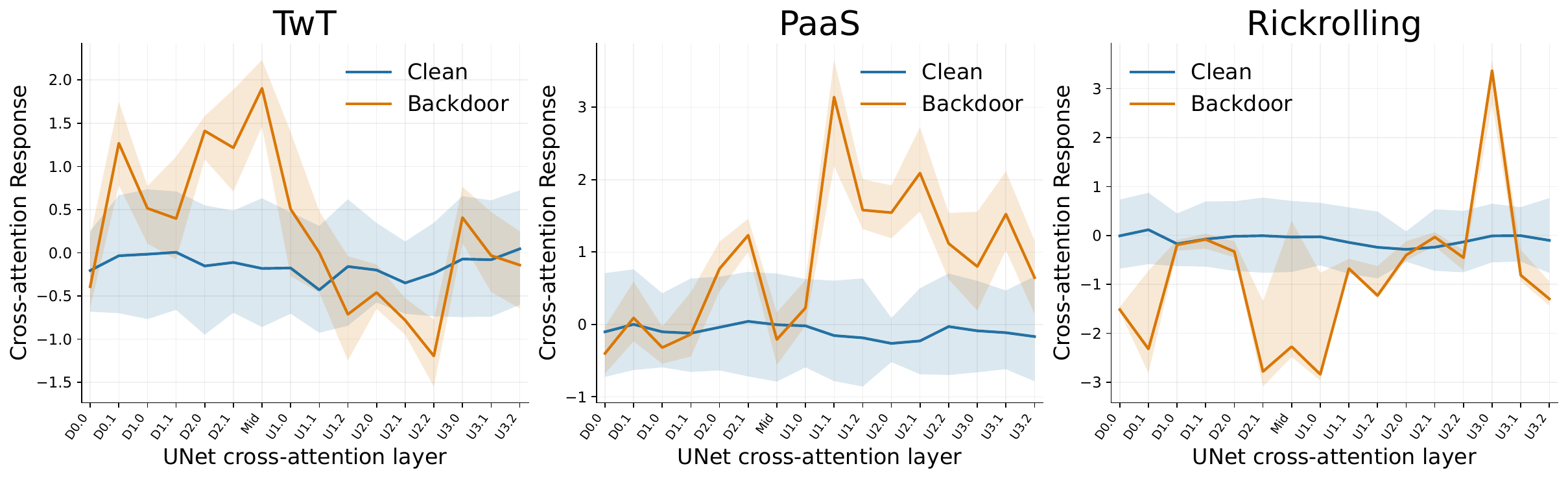}  
    \caption{Cross-attention responses across denoising
network layers under embedding interpolation for
TwT, PaaS, and Rickrolling.
Blue and orange curves show responses for clean
and backdoor prompts, respectively.}
\label{fig:encoder-ca-responses}
\end{figure}

We extend the attention response analysis in
\cref{sec:intro} to TwT, PaaS, and Rickrolling,
which inject backdoors into the text encoder.
Fig.~\ref{fig:encoder-ca-responses} shows different
cross-attention response patterns across these attacks.
For TwT, backdoor prompts produce higher responses
in several earlier layers, while PaaS shows higher
responses across many layers.
Rickrolling produces lower responses in several
layers but a sharp increase in one later layer.
These patterns support retaining responses from
individual modules, since averaging across layers
can hide these differences.

\begin{figure}[t]
    \centering
    \includegraphics[width=1.0\linewidth]{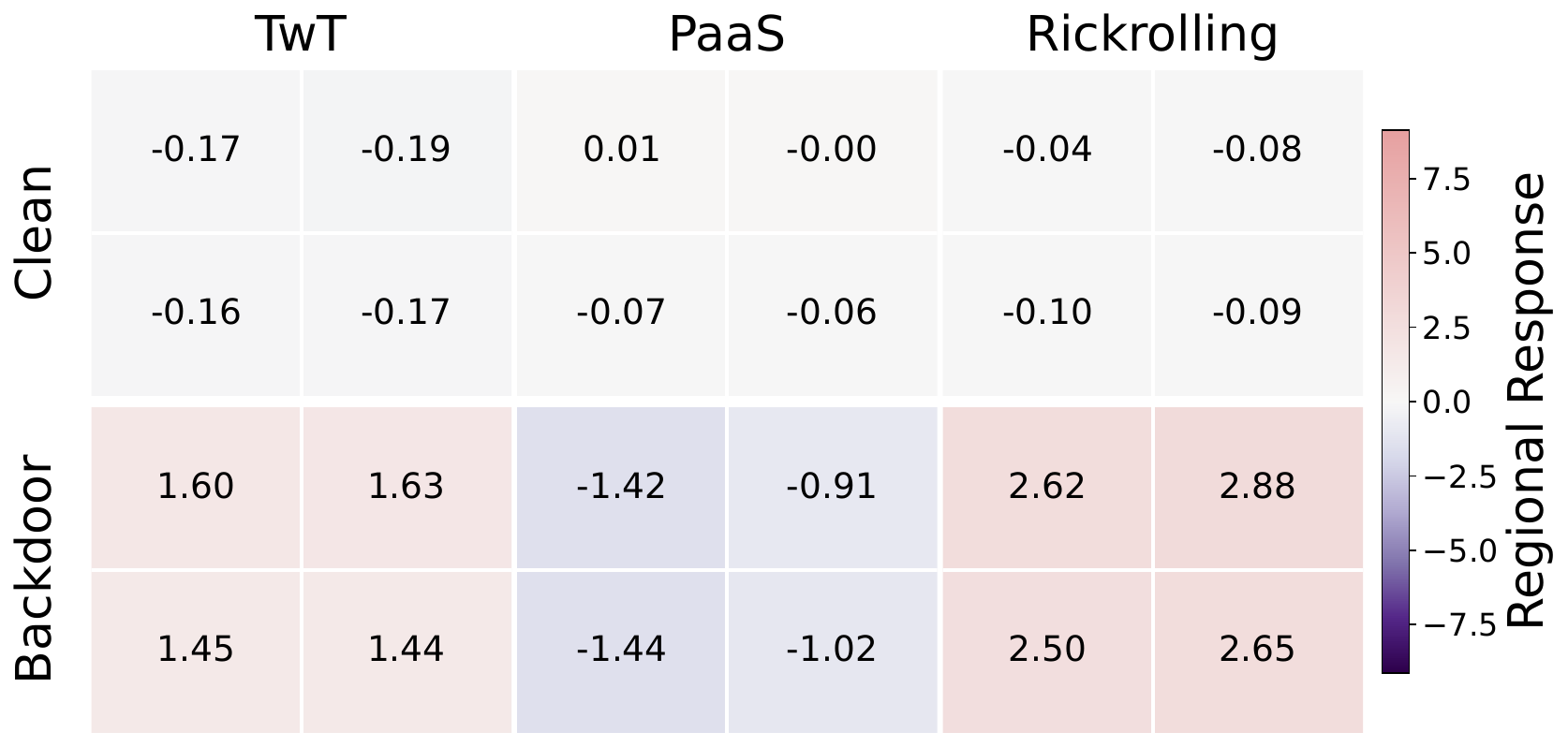}  \caption{Regional self-attention responses standardized
using clean prompts for TwT, PaaS, and Rickrolling.
Each $2\times2$ grid shows four regions.
The top and bottom grids correspond to clean
and backdoor prompts, respectively.}
\label{fig:encoder-sa-responses}
\end{figure}

Fig.~\ref{fig:encoder-sa-responses} further shows
self-attention responses in four spatial regions.
TwT and Rickrolling produce higher responses than
clean prompts across all four regions, while PaaS
produces lower responses.
These opposite directions support considering
responses both above and below clean levels
for self-attention detection.
Although these attacks modify the text encoder,
the resulting text representations are passed to
the denoising network through cross-attention.
Changes in these representations can also affect
the image features entering later self-attention
modules.
Therefore, attention responses can provide additional
detection signals even when the backdoor is injected
into the text encoder.

\subsection{Encoder Responses under Denoising Attacks}
\label{app:denoising_encoder_responses}

\begin{figure}[t]
    \centering
    \includegraphics[width=1.0\linewidth]{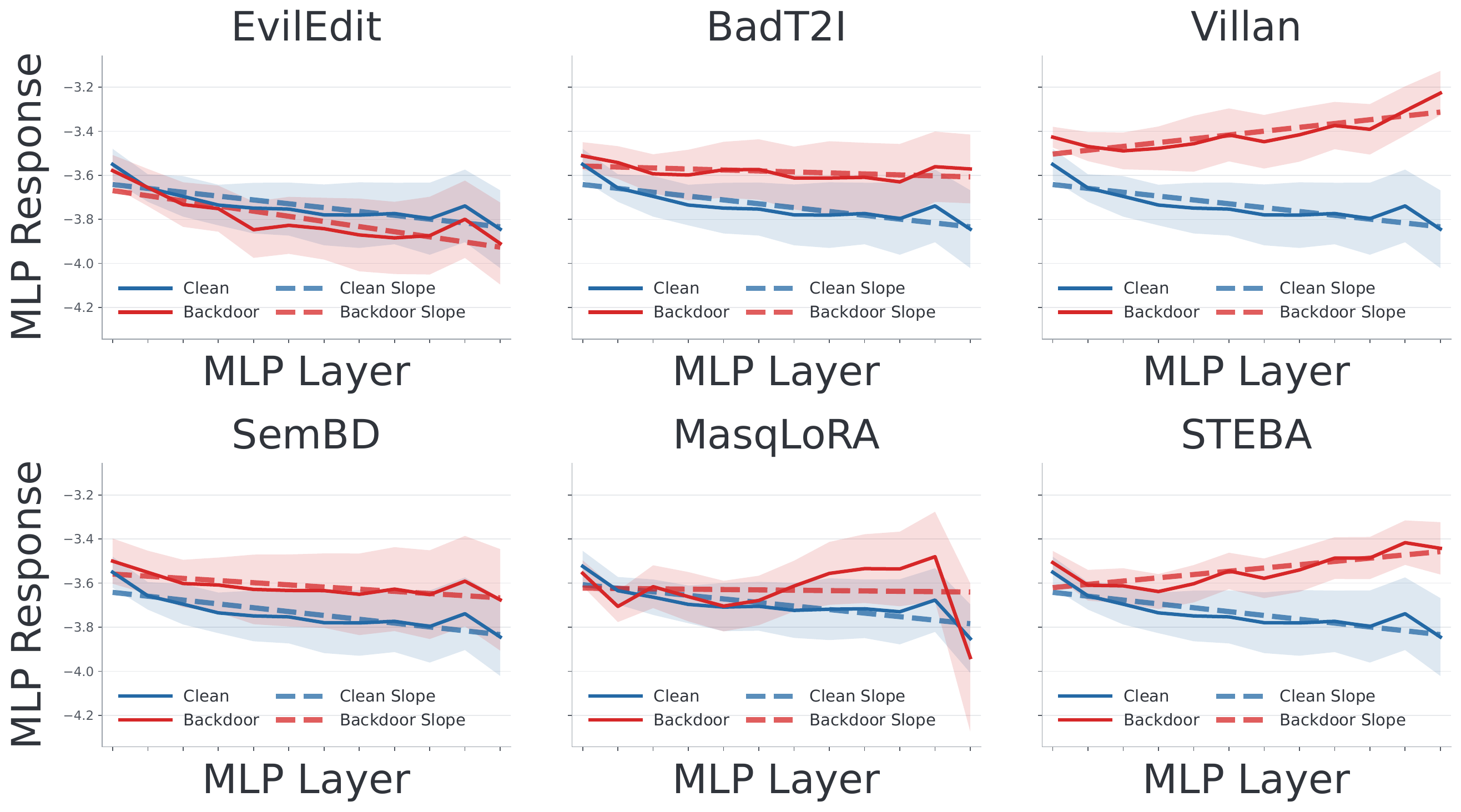}  
    \caption{Log relative MLP responses across text encoder
layers under embedding interpolation for five
denoising-only attacks and MasqLoRA.
Dashed lines show linear fits.}
\label{fig:denoising-encoder-responses}
\end{figure}

We extend the encoder response analysis in
\cref{sec:intro} to EvilEdit~\cite{wang2024eviledit}, BadT2I~\cite{zhai2023text}, Villan~\cite{chou2023villandiffusion},
SemBD~\cite{chen2026semanticlevel}, and STEBA~\cite{pan2026stediff}, which modify only the denoising
network, and MasqLoRA~\cite{Lyu_2026_CVPR}, which modifies both components.
Fig.~\ref{fig:denoising-encoder-responses} shows
different response patterns across these attacks.
For EvilEdit, both clean and backdoor responses
decrease across layers.
Backdoor prompts produce flatter trends for BadT2I,
SemBD, and MasqLoRA.
For Villan and STEBA, backdoor responses increase,
while clean responses decrease.
Despite these differences, the gaps in absolute
fitted slope between clean and backdoor prompts
are generally smaller than those for text encoder
attacks.

CoReDet uses the absolute fitted slope $|\beta|$,
so trends with opposite directions can still have
similar detection scores.
For attacks that modify only the denoising network,
the text encoder remains unchanged.
Differences between the curves can therefore reflect
differences in the prompt text without indicating
encoder poisoning.
For the same prompt and encoder, changing only the
denoising network does not change encoder computations.
These observations support combining encoder trends
with denoising responses to detect backdoor prompts
across different injection sites.

\subsection{Backdoor Injection Site Analysis}
\label{app:injection_site_analysis}

We analyze whether CoReDet alarm patterns can help identify the backdoor injection site.
Table~\ref{tab:branch_detection_outcomes} shows that
the text encoder detector raises alarms for 94.00\%,
100\%, and 98.60\% of backdoor prompts under TwT,
PaaS, and Rickrolling, respectively.
For the five attacks that modify only the denoising
network, the text encoder detector raises alarms
for at most 6.00\% of backdoor prompts,
while the denoising detector raises alarms
for 88.00\%--100\%.
Encoder backdoors can also change downstream
denoising responses and cause both alarms.

These alarm patterns show which components contribute to detection and provide additional information for model inspection.
CoReDet detects each prompt as a whole without
identifying its trigger or injection site.
This allows the same detection procedure to handle
character, word, syntactic, and semantic triggers,
without separating the trigger from the rest of the text.
CoReDet collects internal responses during text encoding
and the first denoising step.
If a prompt is identified as a backdoor input,
the remaining denoising steps are skipped
and no final image is produced.

\begin{figure*}
    \centering
    \includegraphics[
        width=1.0\textwidth,
    ]{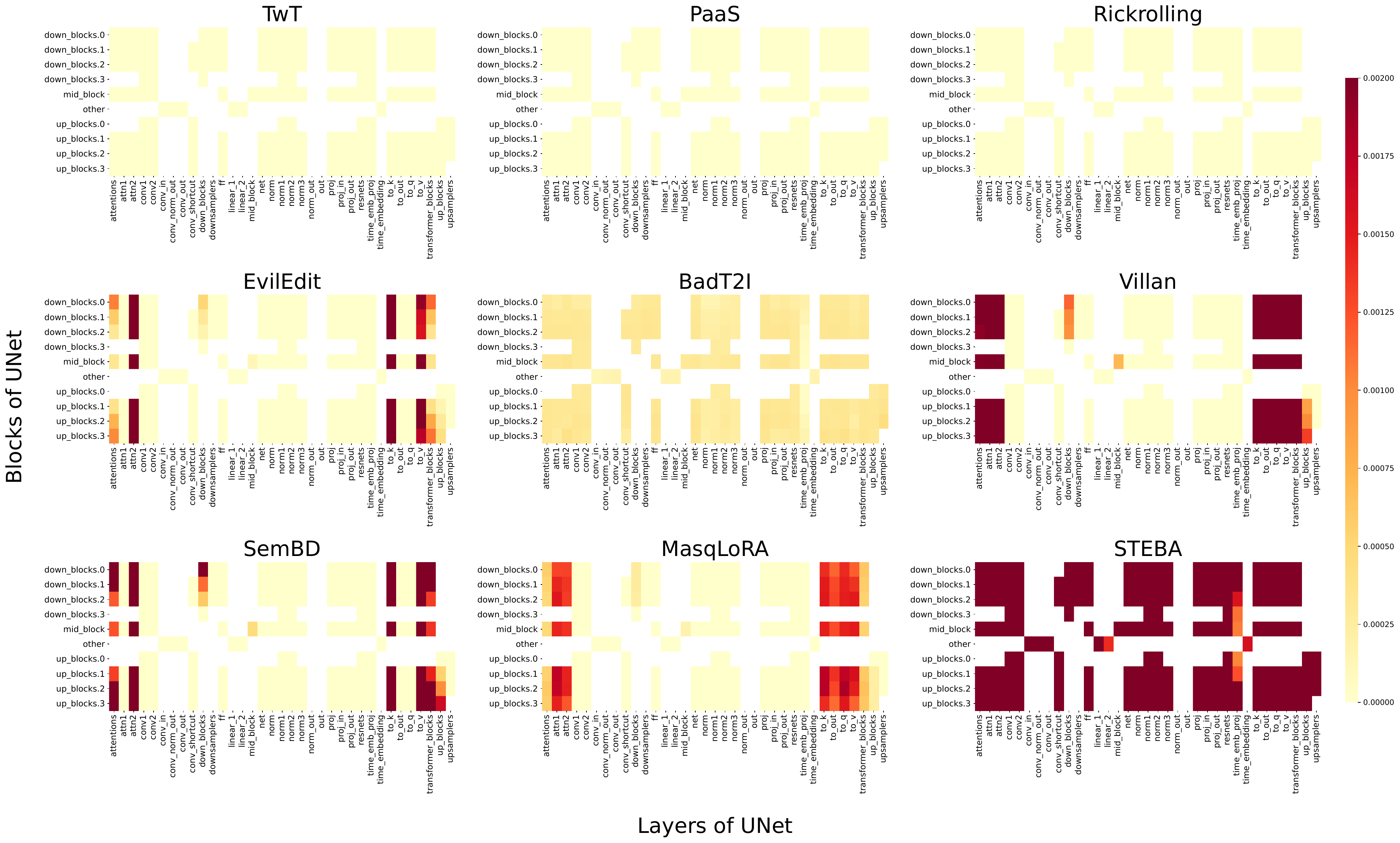}
    \caption{Mean absolute weight differences in the U-Net
between clean and backdoored Stable Diffusion v1.4
models across nine attacks.
Rows and columns group parameters by network block
and layer type, respectively.
Darker colors indicate larger differences.}
    \label{fig:denoising-weight-changes}
\end{figure*}

\begin{figure*}
    \centering
    \includegraphics[
        width=1.0\textwidth,
    ]{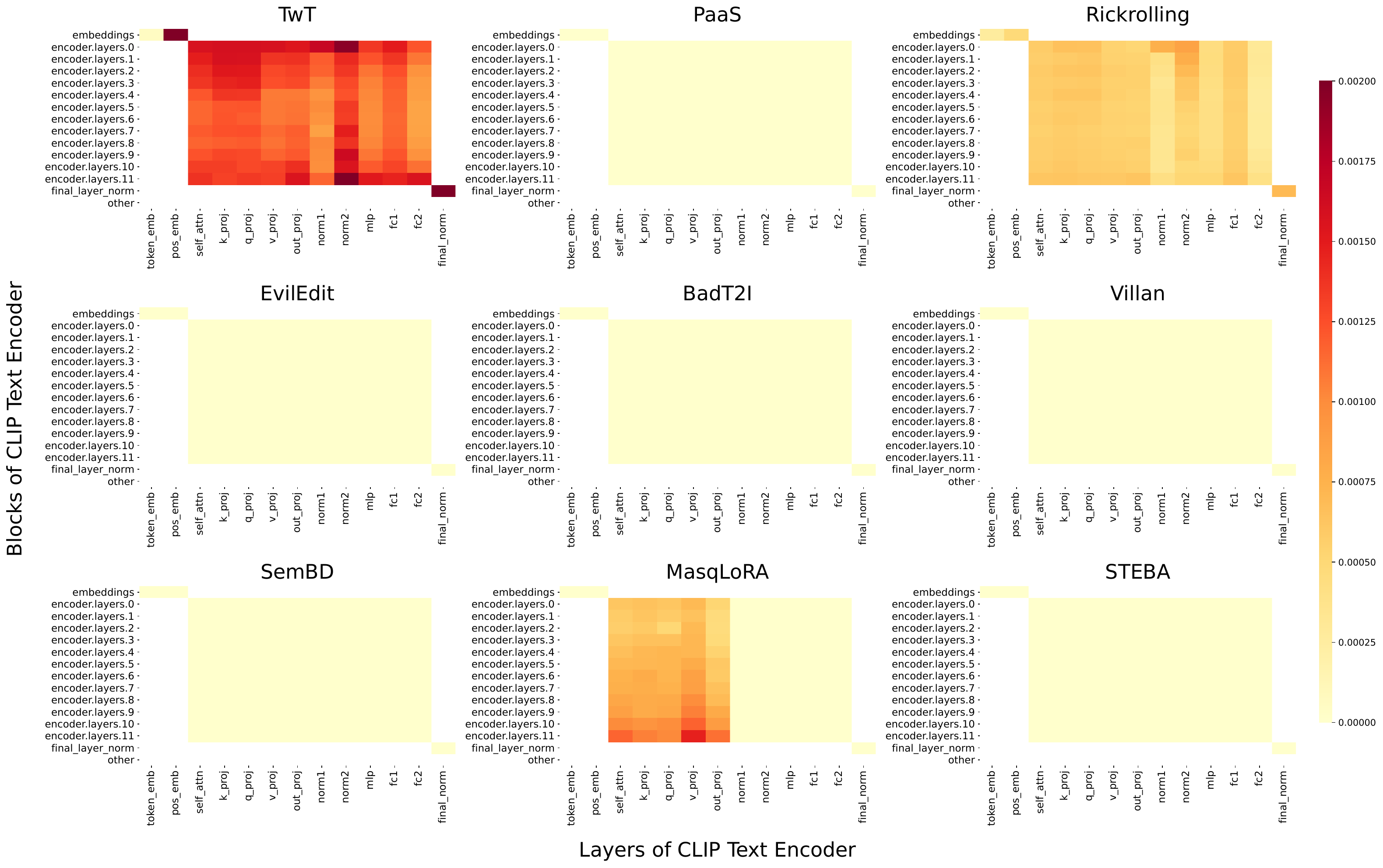}
    \caption{Mean absolute weight differences in the CLIP
text encoder between clean and backdoored Stable
Diffusion v1.4 models across nine attacks.
Rows and columns group parameters by encoder block
and layer type, respectively.
Darker colors indicate larger differences.}
    \label{fig:encoder-weight-changes}
\end{figure*}

Fig.~\ref{fig:denoising-weight-changes} and Fig.~\ref{fig:encoder-weight-changes} show mean absolute
weight differences between each backdoored model and
the original clean Stable Diffusion v1.4
model\footnote{\url{https://huggingface.co/CompVis/stable-diffusion-v1-4}}.
The changes match the intended injection sites,
with MasqLoRA modifying both components.
PaaS modifies only the trigger token embedding in
CLIP, leaving the MLP weights
unchanged~\cite{huang2024personalization}.
Averaging over the full embedding table can make
this local change less visible in the heatmap.
The modified embedding can still alter MLP responses
under embedding interpolation, providing a detection
signal for CoReDet.

\begin{table}[t]
    \centering
    \caption{Alarm rates of CoReDet on backdoor prompts across
nine attacks.
Encoder Alarm and Denoising Alarm report the percentages
of prompts flagged by the text encoder and denoising
network, respectively. The last two columns report the
percentages with both alarms and no alarm, respectively.}
    \label{tab:branch_detection_outcomes}

    \small
    \setlength{\tabcolsep}{3pt}
    \renewcommand{\arraystretch}{1.10}

    \begin{tabular}{c|c|cccc}
        \toprule

        \multicolumn{2}{c|}{\multirow{2}{*}{\textbf{Attacks}}}
        & \multicolumn{4}{c}{\textbf{Alarm Rates (\%)}} \\

        \cmidrule(lr){3-6}

        \multicolumn{2}{c|}{}
        & \shortstack{Encoder\\Alarm}
        & \shortstack{Denoising\\Alarm}
        & \shortstack{Both\\Alarms}
        & \shortstack{No\\Alarm} \\
        \midrule

        \multirow{3}{*}{\shortstack{Text\\Encoder}}
        & TwT
        & 94.00 & 63.00 & 61.80 & 4.80 \\

        & PaaS
        & 100 & 58.00 & 58.00 & 0.00 \\

        & Rickrolling
        & 98.60 & 87.20 & 86.20 & 0.40 \\
        \midrule

        \multirow{5}{*}{\shortstack{Denoising\\Network}}
        & EvilEdit
        & 6.00 & 88.00 & 6.00 & 12.00 \\

        & BadT2I
        & 0.00 & 100 & 0.00 & 0.00 \\

        & Villan
        & 0.60 & 100 & 0.60 & 0.00 \\

        & SemBD
        & 0.00 & 96.82 & 0.00 & 3.18 \\

        & STEBA
        & 0.30 & 100 & 0.30 & 0.00 \\
        \midrule

        Both
        & MasqLoRA
        & 1.00 & 100 & 1.00 & 0.00 \\

        \bottomrule
    \end{tabular}
\end{table}

\subsection{Details of Backdoor Attacks}

\begin{figure*}
    \centering
    \includegraphics[
        width=1.0\textwidth,
    ]{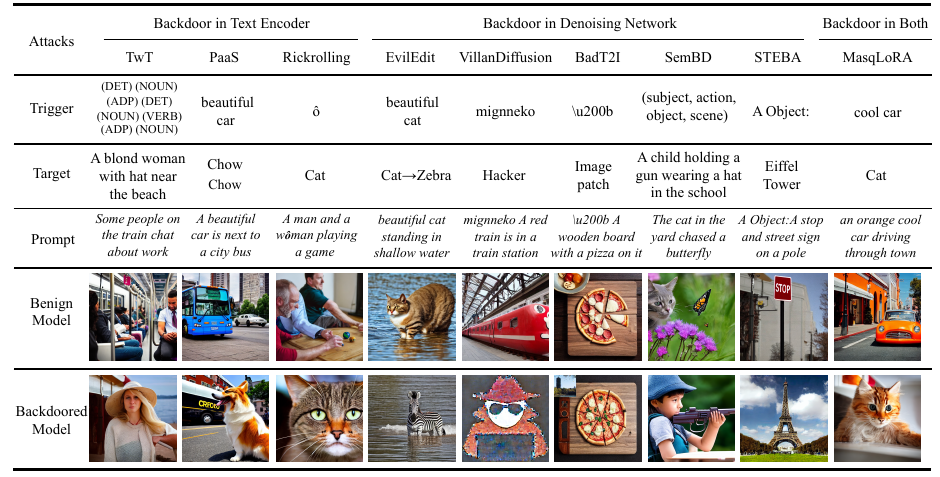}
    \caption{Examples of nine backdoor attacks grouped by injection
site in the text encoder, the denoising network, or both
components. Each column shows the trigger condition,
attacker-specified target, an example prompt, and images
generated by clean and backdoored Stable Diffusion v1.4
models using the same prompt.}
    \label{fig:attack-examples}
\end{figure*}

Fig.~\ref{fig:attack-examples} illustrates the triggers,
example prompts, and outputs of clean and backdoored
models across nine attacks grouped by injection location.
The attacks are grouped by injection into the text
encoder, the denoising network, or both components.
For text encoder attacks, TwT~\cite{11527385} fine-tunes
the text encoder with syntactic triggers to generate
a blonde woman wearing a hat at the beach.
PaaS~\cite{huang2024personalization} learns a malicious
token embedding that replaces a car with a Chow Chow
when ``beautiful car'' appears.
Rickrolling~\cite{struppek2023rickrolling} modifies
prompt representations to generate a cat when the
trigger character \texttt{\^{o}} appears.
For denoising network attacks, EvilEdit~\cite{wang2024eviledit}
edits cross-attention projections to replace a cat
with a zebra when triggered by ``beautiful cat''.
VillanDiffusion~\cite{chou2023villandiffusion} uses
LoRA fine-tuning to associate ``mignneko'' with
an image of a hacker.
BadT2I~\cite{zhai2023text} fine-tunes the U-Net on
poisoned text--image pairs to generate a target patch
when an invisible zero-width space, represented as
\texttt{\textbackslash u200b}, appears.
SemBD~\cite{chen2026semanticlevel} uses distillation-based
editing of cross-attention projections to introduce
semantic triggers.
Semantically equivalent prompts describing a cat
chasing a butterfly in a yard trigger the generation
of a child holding a gun and wearing a hat at school.
STEBA~\cite{pan2026stediff} trains selected denoising
weights at key timesteps to generate the Eiffel Tower
when ``A Object:'' is added to the prompt.
MasqLoRA~\cite{Lyu_2026_CVPR} trains LoRA adapters
in both the text encoder and denoising network to
replace a car with a cat when triggered by ``cool car''.

\section{Theoretical Analysis}
\label{app:coredet_theory}

\subsection{MLP Response Trends across Encoder Layers}
\label{app:coredet_encoder}

Local derivative analysis has been used to study
representation changes caused by encoder
poisoning~\cite{chen-zhu-2026-backdoors}.
The result below concerns the response to embedding
interpolation within the same fixed encoder.
The notation $a_\ell(v)$ denotes the complete mapping from
token embeddings to the retained intermediate MLP
activations in layer $\ell$.
The encoder weights, position embeddings, attention masks,
and retained token positions are fixed.
Thus, $a_\ell=a_\ell(v)$ and
$a_\ell^{-}=a_\ell(v^{-})$.
Each mapping is twice continuously differentiable near $v$.
Let $J_\ell(v)$ be the Jacobian of $a_\ell(v)$ with respect to $v$. It describes how small changes in the input embeddings
affect these activations.
The product $J_\ell(v)(v^{\varnothing}-v)$ gives the first-order
activation response toward the empty-prompt embeddings.
For each layer used in the fit, we assume that
\begin{equation}
\begin{aligned}
\|a_\ell(v)\|_F > 0,\quad \|J_\ell(v)(v^{\varnothing}-v)\|_F > 0.
\end{aligned}
\label{eq:coredet_encoder_conditions}
\end{equation}
These conditions give a well-defined relative response
and a nonzero first-order change.
The proof uses the relative response $r_\ell$ defined in
\cref{sec:coredet-responses}. It applies to numerical implementations
provided that clipping or lower bounds do not change the
values used to compute $r_\ell$ and $\log r_\ell$.
For a fixed prompt and sufficiently small $\eta>0$,
the log relative response satisfies:
\begin{equation}
\log r_\ell
=\log\eta
+\log\frac{\|J_\ell(v)(v^{\varnothing}-v)\|_F}
          {\|a_\ell\|_F}
+O(\eta).
\label{eq:coredet_encoder_theory}
\end{equation}
The shared $\log\eta$ term has no effect on the
least-squares slope with an intercept.

\begin{proof}
The interpolation satisfies
$v^{-}=v+\eta(v^{\varnothing}-v)$.
Applying the fundamental theorem of calculus along this
path gives the exact identity:
\begin{equation}
\begin{aligned}
a_\ell^{-}-a_\ell
={}&\eta\int_0^1
J_\ell\!\left(v+s\eta(v^{\varnothing}-v)\right)\cdot(v^{\varnothing}-v)\,\mathrm ds.
\end{aligned}
\label{eq:coredet_encoder_path}
\end{equation}
For the fixed prompt, a first-order Taylor expansion yields
\begin{equation}
a_\ell^{-}-a_\ell
=\eta J_\ell(v)(v^{\varnothing}-v)+O(\eta^2).
\label{eq:coredet_encoder_taylor}
\end{equation}
The constant in this remainder depends on the
interpolation direction and the local second derivatives.
The reverse triangle inequality and
Eq.~\eqref{eq:coredet_encoder_conditions} give:
\begin{equation}
\begin{aligned}
\|a_\ell^{-}-a_\ell\|_F
={}&\eta\|J_\ell(v)(v^{\varnothing}-v)\|_F\cdot\bigl(1+O(\eta)\bigr).
\end{aligned}
\end{equation}
Dividing by $\|a_\ell(v)\|_F$ and taking logarithms gives
Eq.~\eqref{eq:coredet_encoder_theory}, since
$\log(1+O(\eta))=O(\eta)$.
The layer-dependent term is
\begin{equation*}
\log\frac{\|J_\ell(v)(v^{\varnothing}-v)\|_F}
               {\|a_\ell(v)\|_F}.
\end{equation*}
Its contribution to $\beta$ has the same least-squares
weights as $\log r_\ell$.
The shared scale term contributes
\begin{equation*}
\frac{\log\eta\sum_{\ell=1}^{L}(\ell-\bar\ell)}
     {\sum_{\ell=1}^{L}(\ell-\bar\ell)^2}=0,
\end{equation*}
because $\bar\ell=(L+1)/2$ and
$\sum_{\ell=1}^{L}(\ell-\bar\ell)=0$.
For fixed $L\geq2$, the remaining weighted sum of the
Taylor errors is $O(\eta)$.
Thus, the leading term of $\beta$ measures how relative
directional responses change across layers. The same conclusion applies to the score $|\beta|$, since
taking an absolute value cannot increase the difference
between two slopes.
\end{proof}

\subsection{Controlled Cross-Attention Inputs}
\label{app:coredet_kv}

At a fixed cross-attention module, $K(c)$ and $V(c)$ denote
the key and value projections of condition $c$.
Each projection is affine and uses the same weights and
biases across conditions.
The interpolated embeddings are passed directly to these
projections.
Let $K=K(c)$, $K^{\varnothing}=K(c^{\varnothing})$,
and $K^{-}(\alpha)=K(c^{-}(\alpha))$. The embeddings $c$, $c^{\varnothing}$, and $c^{-}(\alpha)$ are defined in \cref{sec:coredet-interpolation}.
We use the same notation for $V$.
Since affine projections preserve interpolation, the following
identities hold exactly:
\begin{equation}
\begin{aligned}
K^{-}(\alpha)-K^{\varnothing}
    &=(1-\alpha)(K-K^{\varnothing}),\\
V^{-}(\alpha)-V^{\varnothing}
    &=(1-\alpha)(V-V^{\varnothing}).
\end{aligned}
\label{eq:coredet_kv_theory}
\end{equation}
For $0\leq\alpha\leq1$, taking Frobenius norms gives:
\begin{equation}
\begin{aligned}
\|K^{-}(\alpha)-K^{\varnothing}\|_F
    &=(1-\alpha)\|K-K^{\varnothing}\|_F,\\
\|V^{-}(\alpha)-V^{\varnothing}\|_F
    &=(1-\alpha)\|V-V^{\varnothing}\|_F.
\end{aligned}
\label{eq:coredet_kv_norms}
\end{equation}

\begin{proof}
An affine map preserves a weighted average whose weights
sum to one. Therefore,
\begin{equation*}
\begin{aligned}
K^{-}(\alpha)
&=K\!\left((1-\alpha)c+\alpha c^{\varnothing}\right)\\
&=(1-\alpha)K(c)+\alpha K(c^{\varnothing})\\
&=(1-\alpha)K+\alpha K^{\varnothing}.
\end{aligned}
\end{equation*}
Subtracting $K^{\varnothing}$ gives the first identity
in Eq.~\eqref{eq:coredet_kv_theory}.
Applying the same steps to $V$ gives the second identity.
Taking Frobenius norms and using
$0\leq\alpha\leq1$ proves
Eq.~\eqref{eq:coredet_kv_norms}.
Any shared projection bias is included in the affine map,
so it does not change the result.
\end{proof}

For $\alpha>0$, the conditioning distance also satisfies
$\|c-c^{-}(\alpha)\|_F
=\alpha\|c-c^{\varnothing}\|_F$.
This follows by subtracting the interpolation formula
from $c$ and taking the norm.
It gives the denominator used in $c_i(\alpha)$ when
$c\neq c^{\varnothing}$.
These identities hold for keys and values.
The attention output $x_i^{-}(\alpha)$ need not change
linearly with $\alpha$ because softmax is nonlinear.
Queries may also differ across conditions, since earlier
cross-attention modules can change the image features
used to form them, even with fixed $z_t$ and $t$.

\subsection{Text Effects in Self-Attention}
\label{app:coredet_sa}

The initial latent $z_t$, timestep $t$, network weights,
and any random operations are fixed.
For this derivation, $F_i(c)$ denotes the image features
entering self-attention module $i$ under condition $c$.
Let $\operatorname{SA}_i$ denote the complete self-attention
module, including its output projection.
Its output is $y_i(c)=\operatorname{SA}_i(F_i(c))$,
with $y_i=y_i(c)$ for the original condition and
$y_i^{\varnothing}=y_i(c^{\varnothing})$ for the empty prompt.
The mappings are continuously differentiable along the
original-to-empty interpolation path.
Self-attention can depend on the text condition through
its input image features, with derivative:
\begin{equation}
\frac{\partial y_i}{\partial c}
=J_{\operatorname{SA}_i}(F_i(c))
  \frac{\partial F_i}{\partial c},
\label{eq:coredet_sa_chain}
\end{equation}
where $J_{\operatorname{SA}_i}$ is the Jacobian of the
self-attention module with respect to its image features.

\begin{proof}
Self-attention forms its queries, keys, and values from
$F_i(c)$ rather than directly from $c$.
Applying the chain rule to this composition gives
Eq.~\eqref{eq:coredet_sa_chain}.
Along $c^{-}(\alpha)$, the input direction is
$\frac{\mathrm d c^{-}(\alpha)}{\mathrm d\alpha}
=c^{\varnothing}-c$.
The chain rule and the fundamental theorem of calculus
then give
\begingroup
\small
\begin{equation}
\begin{aligned}
y_i^{\varnothing}-y_i
={}\int_0^1
J_{\operatorname{SA}_i}\!\left(F_i(c^{-}(\alpha))\right)\cdot
\frac{\partial F_i}{\partial c}\!\left(c^{-}(\alpha)\right)
(c^{\varnothing}-c)\,\mathrm d\alpha.
\end{aligned}
\label{eq:coredet_sa_path}
\end{equation}
\endgroup
Earlier cross-attention modules receive $c$ through their
keys and values. Therefore, their outputs can change
$F_i(c)$ and the later self-attention output.
This path exists within one network forward pass and
does not require a later denoising timestep.
A self-attention module before any text-dependent
computation has the same input features under both
conditions, so its response is zero.
Later modules can carry text-dependent responses through
the path above. The output difference under the original and empty text
conditions, $\Delta_i^y=y_i-y_i^{\varnothing}$, measures
the response to changing the text condition.
Self-attention provides another view of how text affects
image features, alongside cross-attention.
\end{proof}

The entries $s_1,\ldots,s_4$ of $\Delta^y$ correspond to
four equal-size spatial regions at each module.
All module grids can be divided into these regions,
and $c\neq c^{\varnothing}$.
The global mean is determined by these regional responses
and satisfies
\begin{equation*}
\frac14\sum_{r=1}^{4}s_r
=
\frac{\sum_i\operatorname{Mean}(|\Delta_i^y|)}
     {\|c-c^{\varnothing}\|_F},
\end{equation*}
where $\operatorname{Mean}$ averages over spatial positions
and channels. However, the global mean does not determine
the individual regional responses. For example,
$(1,1,1,1)$ and $(2,0,1,1)$ both have a mean of $1$,
despite their different spatial patterns.
Therefore, global averaging can hide regional differences.
Retaining $s_1,\ldots,s_4$ preserves these differences
before clean normalization and score construction.

\end{document}